\documentclass[%
 reprint,
 amsmath,amssymb,
 aps,
 pre,
 floatfix,
]{revtex4-2}

\usepackage{graphicx}
\usepackage{dcolumn}
\usepackage{bm}
\usepackage{xcolor}
\usepackage[colorlinks=true,allcolors=blue]{hyperref}

\newcommand{\bp}{\boldsymbol{p}}
\newcommand{\be}{\hat{\boldsymbol{e}}}
\newcommand{\bh}{\hat{\boldsymbol{h}}}
\newcommand{\bk}{\hat{\boldsymbol{k}}}
\newcommand{\bu}{\boldsymbol{u}}
\newcommand{\bO}{\boldsymbol{\Omega}}
\newcommand{\bT}{\boldsymbol{T}}
\newcommand{\bS}{\boldsymbol{\mathsf{E}}}
\newcommand{\gd}{\dot{\gamma}}
\newcommand{\La}{\Lambda}
\newcommand{\eps}{\varepsilon}
\newcommand{\Pe}{\mathit{Pe}} 
\newcommand{\Wi}{\mathit{Wi}} 

\begin{document}

\title{Optical locking of a sheared dielectric spheroid: An exact saddle-node-on-invariant-circle threshold and its stochastic rounding}

\author{Himanshu Mishra}
\author{Mohd.~Meraj Khan}
\author{Anubhab Roy}
\author{Arnab Choudhury}
 \email{arnab.choudhury@cacs.iitm.ac.in}
\affiliation{%
 Department of Applied Mechanics and Biomedical Engineering, Indian Institute of Technology Madras, Chennai 600\,036, India
}%


\begin{abstract}

A small prolate spheroid in simple shear flow tumbles along a degenerate family of Jeffery orbits, whereas a linearly polarized light beam pulls its long axis toward the polarization direction. We study the competition of the two torques when the beam propagates along the vorticity axis. In the dipole limit any optical torque destroys the Jeffery degeneracy and drives the orientation onto the flow--gradient plane; we verify this attraction numerically for particles up to about half a wavelength long. On this plane the azimuth obeys the Adler equation, and tumbling ends at a saddle-node-on-invariant-circle bifurcation when the ratio of optical to hydrodynamic torque exceeds a critical value set by the particle shape alone. We prove that the sinusoidal torque behind this classical threshold is exact on the plane at every particle size, so that finite size enters only through the torque coefficient. Rotational Brownian motion, treated with Langevin simulations and the Fokker--Planck equation, rounds the transition. Near the threshold and at large rotational P\'eclet number, the tumbling frequency follows a universal scaling law without adjustable parameters, and the particle still tumbles at the threshold itself. For a high-index spheroid in water, we estimate that the transition can be reached with near-infrared powers of tens to hundreds of milliwatts.
\end{abstract}

\maketitle

\section{Introduction}\label{sec:intro}

Optical tweezers trap and manipulate microscopic particles with a focused laser beam and are widely used in biophysics and biotechnology~\cite{ponelies1994laser,bayoudh2003orientation,volpe2006dynamicsAPL}. Since \citet{ashkin1970acceleration} first trapped particles by radiation pressure, the forces on trapped spheres have been studied extensively~\cite{ashkin1986observation,rohrbach2001optical,simpson2006numerical}, but many particles of practical interest are nonspherical. A spheroid receives both a force~\cite{nieminen2007optical,sosa2009optical} and a torque~\cite{nieminen2007optical,simpson2007optical} from the beam. Depending on its size and aspect ratio, a prolate spheroid aligns its long axis in a linearly polarized beam either with the beam axis or with the polarization direction~\cite{cao2014equilibrium,li2016optical,simpson2007optical}; a tightly focused radially polarized beam aligns a small spheroid with the beam axis~\cite{li2015trapping}, and circularly polarized light can drive sustained rotation of birefringent or flattened particles~\cite{friese1998optical,bishop2003optical}. The polarization of a trap also orients biological particles such as chloroplasts and chromosomes, in chloroplasts partly through birefringence~\cite{garab2005alignment}. In the induced-dipole limit the alignment torque has the form $\propto(\be\!\cdot\!\bp)(\bp\!\times\!\be)$, where $\bp$ is the unit orientation vector along the symmetry axis and $\be$ the polarization direction~\cite{bohren2008absorption,li2016optical,simpson2007optical}. This torque aligns and rotates nanorods in linearly polarized light~\cite{shelton2005nonlinearPRE}, whereas gold nanorods trapped against a glass surface in resonant circularly polarized light are rotated mainly by a scattering torque~\cite{shao2015gold}. Optical torques have been reviewed by \citet{he2025review}. Our group has recently developed lattice-Boltzmann solvers for electromagnetic scattering by curved surfaces~\cite{khan2024electromagnetic,khan2026lattice}.

\citet{shelton2005nonlinearPRE} studied the competition between optical torque and viscous drag for nanorods in a quiescent fluid. For a linear polarization that rotates at a fixed rate, they derived an equation of Adler type for the phase lag of the rod and identified the saddle-node bifurcation at which the rod ceases to follow the polarization; \citet{simpson2007optical} solved the same equation for an oblate spheroid with a $T$-matrix torque. Near this bifurcation, a birefringent particle in an optical torque wrench is excitable~\cite{pedaci2011excitable}. In a frame that rotates with the polarization the viscous drag plays the role that the vorticity plays here. In many applications, however, the fluid is in motion. In simple shear flow a small spheroid tumbles along Jeffery orbits~\cite{jeffery1922motion}. The problem is degenerate: each initial condition selects its own closed orbit on the unit sphere $S^2$, and no final orientation is preferred. Weak effects such as Brownian motion~\cite{hinch1972effect} or fluid inertia~\cite{subramanian2005inertial,dabade2016effect} lift this degeneracy; for a spheroid settling in shear, the bifurcations and the stochastic alignment have been mapped recently~\cite{mishra2026orientation}.

External fields also break the degeneracy. A dielectric or paramagnetic spheroid in a uniform electric or magnetic field experiences an induced-dipole torque of the form above, and its competition with shear is a classical problem: Mason and coworkers studied the arrest of rotation above a critical electric field~\cite{allan1962particle,chaffey1964particle}, and \citet{sobecki2018dynamics} determined the critical magnetic field for paramagnetic ellipsoids. Below the critical field the polar angle of a paramagnetic spheroid drifts toward the field plane while its azimuth keeps rotating~\cite{sobecki2019three}. Kumaran analyzed the bifurcations of dipolar spheroids~\cite{kumaran2020bifurcations} and the steady and rotating states of polarizable spheroids~\cite{kumaran2021dynamics,kumaran2021steady}, and Brownian dipolar spheroids have been studied for their rheology~\cite{strand1992dynamics,almog1998rheology,brenner1974transport}. These studies all rest on the induced-dipole torque, which holds for light only when the particle is much smaller than the wavelength. Here we go beyond this limit and prove that the locking threshold in shear remains exact at every particle size, although retardation and higher multipoles change the torque.

What the optical problem adds is threefold. First, a particle of size comparable to the wavelength experiences retardation, magnetic-dipole and higher-multipole torques, which could change the dipole-limit picture. The sinusoidal form of the torque about the beam axis is known to survive, up to an offset and a phase, for a particle of any shape~\cite{simpson2007polarization,bishop2003optical,simpson2007optical}, but to our knowledge its consequence for a sheared particle has not been worked out. We use the symmetry of the full electrodynamic ($T$-matrix) torque to show two results that hold at every size parameter when the beam propagates along the vorticity axis. The other two torque components vanish on the flow--gradient plane, so that this plane is an exact invariant set. The azimuthal torque on it is exactly proportional to $\sin2\phi$, with $\phi$ the azimuthal angle of $\bp$. On this plane the threshold $\La_c=\sqrt{1-B^2}$ on the ratio $\La$ of the optical to the viscous torque, with $B$ the Bretherton factor, is therefore exact beyond the dipole limit, and finite size enters only through a torque coefficient, which we compute with a validated $T$-matrix code. At finite size we verify the attraction to the plane numerically.

Second, the optical coupling can be tuned through the laser power at fixed shear rate and, apart from laser heating, at fixed rotational P\'eclet number $\Pe$. We use this to give a stochastic description of the transition, including a parameter-free scaling law for its rounding by noise. In the dipole limit the optical problem is equivalent to that of a settling oblate spheroid (Sec.~\ref{sec:formulation}), which two of us studied recently~\cite{mishra2026orientation}; the Fokker--Planck formulation follows that work. The scaling law is that of a noisy saddle-node bifurcation~\cite{sigeti1989pseudo,lindner2004effects,purrello2017creep,hathcock2021reaction}; what is new is its application to the locking of a sheared spheroid and its test against the full Fokker--Planck equation on the sphere.

Third, we estimate the laser power and shear rate at which the transition could be observed, and the conditions under which the trap retains the particle against the shear.

Section~\ref{sec:formulation} formulates the problem and estimates the parameters. Section~\ref{sec:T-matrix} derives the structure of the exact radiation torque and Sec.~\ref{sec:Tmatrix_numerics} evaluates its coefficients. Sections~\ref{sec:dyn} and~\ref{sec:noise} treat the deterministic dynamics and the effect of Brownian motion.

\section{Problem formulation}\label{sec:formulation}

\begin{figure}
    \centering
    \includegraphics[width=0.85\linewidth]{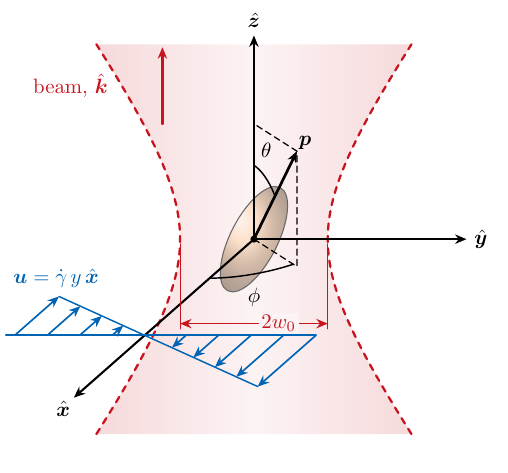}
    \caption{Schematic of a spheroid in simple shear flow $\bu=\gd y\,\hat{\boldsymbol{x}}$ (blue). The orientation is given by the unit vector $\bp$, with polar angle $\theta$ measured from $\hat{\boldsymbol{z}}$ and azimuthal angle $\phi$ measured from $\hat{\boldsymbol{x}}$. The particle is drawn translucent to show the origin of the coordinate axes at its center. A beam (red), linearly polarized along $\be=\hat{\boldsymbol{x}}$, propagates along $\bk=\hat{\boldsymbol{z}}$; its waist, of radius $w_0$, lies at the center of the particle. }
    \label{fig:sf}
\end{figure}

We consider a rigid prolate spheroid with semimajor axis $a$, equatorial radius $b$ and aspect ratio $\kappa\equiv a/b\geq1$ in an unbounded Newtonian fluid of viscosity $\mu$. The simple shear flow has its flow, velocity-gradient and vorticity axes along $\hat{\boldsymbol{x}}$, $\hat{\boldsymbol{y}}$ and $\hat{\boldsymbol{z}}$ (Fig.~\ref{fig:sf}), with velocity $\bu_\infty=\gd y\,\hat{\boldsymbol{x}}$, rotation rate $\bO_\infty=-\tfrac12\gd\,\hat{\boldsymbol{z}}$ and rate-of-strain tensor $\bS_\infty=\tfrac12\gd(\hat{\boldsymbol{x}}\hat{\boldsymbol{y}}+\hat{\boldsymbol{y}}\hat{\boldsymbol{x}})$, where $\gd$ is the shear rate. The unit orientation vector $\bp$ along the symmetry axis has polar angle $\theta$, measured from $\hat{\boldsymbol{z}}$, and azimuthal angle $\phi$, measured from $\hat{\boldsymbol{x}}$ toward $\hat{\boldsymbol{y}}$. The particle Reynolds number $\rho_f\gd a^2/\mu$, with $\rho_f$ the density of the fluid, is at most $2\times10^{-3}$ for the parameters of Sec.~\ref{sec:parameters}, so the flow around the particle is a Stokes flow. The effects of particle inertia are negligible, and the force of the optical trap (Sec.~\ref{sec:trap}) produces no hydrodynamic torque, because the translation and rotation of a spheroid are decoupled in unbounded Stokes flow~\cite{kim2013microhydrodynamics}.

A torque-free spheroid obeys the Jeffery equation~\cite{jeffery1922motion,kim2013microhydrodynamics}
\begin{equation}
\frac{\mathrm{d}\bp}{\mathrm{d}t} = \bO_\infty\!\times\!\bp + B\,[\bS_\infty\!\cdot\!\bp - (\bp\!\cdot\!\bS_\infty\!\cdot\!\bp)\bp],
\label{eq:Jeffery}
\end{equation}
with the Bretherton factor~\cite{bretherton1962motion} $B=(\kappa^2-1)/(\kappa^2+1)\in[0,1)$. Equation~\eqref{eq:Jeffery} conserves the orbit constant $C_J=|\tan\theta|\,\sqrt{\cos^2\phi+\kappa^{2}\sin^2\phi}$, which ranges from $0$ (log-rolling about $\hat{\boldsymbol{z}}$) to $\infty$ (tumbling in the flow--gradient plane).

A plane wave linearly polarized along $\be=\hat{\boldsymbol{x}}$ propagates along $\bk=\hat{\boldsymbol{z}}$, with complex amplitude $E_0$, angular frequency $\omega$ and wavenumber $k_m=n_m\omega/c$ in the medium of refractive index $n_m$, where $c$ is the speed of light in vacuum. We write $\bh=\bk\times\be=\hat{\boldsymbol{y}}$ for the direction of the magnetic field and denote the size parameter $k_ma$ by $ka$. The flow and the beam are unchanged by a half-turn about $\hat{\boldsymbol z}$. Since $\bp$ and $-\bp$ describe the same orientation, this is equivalent to $p_z\to-p_z$, and the flow--gradient plane $p_z=0$ is therefore invariant.

For $ka\ll1$ the spheroid acts as an induced electric dipole with the polarizabilities
\begin{equation}
\alpha_j = \frac{V(\eps_r-1)}{1+(\eps_r-1)L_j},\quad j\in\{\parallel,\perp\},
\label{eq:alphaJ}
\end{equation}
along and perpendicular to the symmetry axis. Here $V=(4/3)\pi ab^2$, $\eps_r$ is the permittivity of the particle relative to that of the medium, $\eps_m=n_m^2\eps_0$ is the permittivity of the medium, with $\eps_0$ that of free space, and the depolarization factors are $L_\parallel=(1-e^2)e^{-3}\{\tfrac12\ln[(1+e)/(1-e)]-e\}$ and $L_\perp=\tfrac12(1-L_\parallel)$, with eccentricity $e=\sqrt{1-1/\kappa^2}$. We write the cycle-averaged torque as
\begin{equation}
\langle\bT_{\mathrm{opt}}\rangle = \frac{\eps_m |E_0|^2}{2}\,V\,C(\kappa,ka,\eps_r)\,(\be\!\cdot\!\bp)(\bp\!\times\!\be).
\label{eq:Topt_master}
\end{equation}
In the Rayleigh limit this is the classical induced-dipole torque~\cite{bohren2008absorption}, and the dimensionless coefficient reduces to
\begin{align}
C_0(\kappa,\eps_r) &= \frac{\mathrm{Re}(\alpha_\parallel-\alpha_\perp)}{V}\nonumber\\
&= \frac{(\eps_r-1)^2(L_\perp-L_\parallel)}{[1+(\eps_r-1)L_\parallel][1+(\eps_r-1)L_\perp]},
\label{eq:C0}
\end{align}
where the second line is for a lossless particle. For $\kappa>1$ and $\eps_r>1$, $C_0>0$: the long axis is pulled toward $\be$. Equation~\eqref{eq:Topt_master} is tested against the exact electrodynamic torque in Secs.~\ref{sec:T-matrix} and~\ref{sec:Tmatrix_numerics}. The instantaneous torque also has a component at $2\omega$, but the optical period ($3.5\,\mathrm{fs}$) is at least nine orders of magnitude shorter than the mechanical time scales ($10^{-5}$--$10^{-2}\,\mathrm{s}$), so the resulting oscillation of $\bp$ is negligible.

Balancing Eq.~\eqref{eq:Topt_master} against the rotational resistance $8\pi\mu a^3Y_C$, where $Y_C(\kappa)$ is the transverse resistance function~\cite{kim2013microhydrodynamics}, gives, with $\tau\equiv\gd t$ and a tilde for dimensionless quantities,
\begin{multline}\label{eq:master}
     \dfrac{\mathrm{d}\bp}{\mathrm{d}\tau} = \boldsymbol{\mathcal{F}} =\tilde{\bO}_\infty\!\times\!\bp + B\left[\tilde{\bS}_\infty\!\cdot\!\bp -\left(\bp\!\cdot\!\tilde{\bS}_\infty\!\cdot\!\bp\right)\bp\right]
 \\
+\La(\be\!\cdot\!\bp)\left[\be-(\be\!\cdot\!\bp)\bp\right],
\end{multline}
\begin{equation}
\La = \frac{\eps_m|E_0|^2 V C}{16\pi\mu a^{3} Y_C \gd}
= \frac{n_m\,P\,C\,V}{4\pi^2\,c\,\mu\,a^{3} Y_C \gd\,w_0^2}.
\label{eq:Lambda_def}
\end{equation}
The second form of $\La$ uses the peak intensity $I_0=2P/(\pi w_0^2)$ of a Gaussian beam of power $P$ and waist radius $w_0$, with $\eps_m|E_0|^2=2n_mI_0/c$. The dynamics depends only on $B$ and $\La$.

Equation~\eqref{eq:master} also describes a settling particle. A quarter-turn about the vorticity axis carries $\be$ into $\hat{\boldsymbol{y}}$ and, because it reverses the strain, changes the sign of $B$. The result is the equation derived by \citet{mishra2026orientation} for an oblate spheroid of aspect ratio $1/\kappa$ that settles in the same shear with gravity along the velocity-gradient axis, with $\La$ in place of its signed settling parameter $\mathcal{K}_p$. This equivalence holds for the torque of Eq.~\eqref{eq:Topt_master}, and it includes isotropic rotational diffusion (Sec.~\ref{sec:noise}).

\subsection{Beam and trap}\label{sec:trap}

The gradient force of the focused beam gives, in the dipole approximation, the lateral trap stiffness and depth
\begin{equation}
k_r=\frac{4n_mP\,\mathrm{Re}\,\alpha_\perp}{\pi c\,w_0^4},
\qquad
U_0=\tfrac14k_rw_0^2 .
\label{eq:trap}
\end{equation}
We use $\alpha_\perp$, the smaller of the two polarizabilities, so Eq.~\eqref{eq:trap} is a lower estimate for every orientation. Retention requires $U_0\gg k_BT$, with $k_BT$ the thermal energy, and two further conditions. The first concerns the beam axis. A single beam also pushes the particle along $\hat{\boldsymbol z}$. For the reference particle of Sec.~\ref{sec:parameters}, locked near the polarization direction, the scattering force ($0.29\,\mathrm{pN}$ at the focus for $45\,\mathrm{mW}$, from the plane-wave $T$-matrix) exceeds the axial gradient force at every height. The margin is small: in the paraxial dipole estimate the gradient force reaches about $0.9$ of the scattering force. Both are proportional to $P$, so a single beam of this aperture does not hold the locked particle at any power. To hold the particle axially, we propose two counterpropagating beams with a common focus, equal powers, the same linear polarization and no mutual coherence. We do not simulate this arrangement explicitly: the torque is calculated for a single beam, and $P$ denotes the total power of the two. Their scattering forces cancel at the focus and their torques add; because the symmetry arguments of Sec.~\ref{sec:T-matrix} apply to each beam, the results below hold without change. 

The second condition concerns the shear. We take the trap to be centered on the zero-velocity plane $y=0$ of a flow cell with countermoving boundaries~\cite{wu2007new}. The walls are many particle lengths away, so their effect on the rotation of the particle is negligible~\cite{bishop2004optical}. If the center is displaced from this plane by $y_0$, the drag must remain below the maximum lateral force of the trap, which requires $|y_0|<0.3\,w_0/\Wi$, where $\Wi=\zeta_t\gd/k_r$ is the Weissenberg number of the trap and $\zeta_t$ the translational friction coefficient. Thermal escape assisted by the shear~\cite{kienle2011shear} sets a stricter limit (Sec.~\ref{sec:parameters}).

The finite waist has a second effect. The intensity gradient across the particle produces a torque of relative order $(a/w_0)^2$ that tends to align the long axis with the beam axis. In focused beams it aligns all but the smallest prolate spheroids with that axis~\cite{simpson2007optical}. Its size $\beta_g$ relative to the alignment torque, defined in Sec.~\ref{sec:working_approx}, is $0.052$ for $w_0=0.6\,\mu\mathrm{m}$ and $0.085$ for $w_0=0.4\,\mu\mathrm{m}$ for the reference particle, from the focused-beam calculation of Sec.~\ref{sec:equator_exact}. This torque does not change the equatorial dynamics or the threshold.

\subsection{Reference parameters}\label{sec:parameters}

The transition requires $\La=O(1)$, $ka\lesssim1$, weak absorption, and a rotational P\'eclet number $\Pe=\gd/D_r$, with $D_r$ the rotational diffusivity, of order $10^2$ or larger. Our reference is a transparent spheroid with $\kappa=2$ and $\eps_r=2.10$ (refractive index $1.92$) in water ($n_m=1.326$ at the vacuum wavelength $\lambda_0=1064\,\mathrm{nm}$, interpolated from tabulated data~\cite{hale1973optical}); stoichiometric silicon nitride (index $\simeq2.0$~\cite{luke2015broadband}) gives $\eps_r\simeq2.3$ and a slightly larger $C$. Choosing $ka=1$ fixes $a=128\,\mathrm{nm}$, and Sec.~\ref{sec:Tmatrix_numerics} gives $C=1.217\,C_0=0.204$. With $w_0=0.6\,\mu\mathrm{m}$ (numerical aperture $\simeq0.55$), $\mu=1.0\,\mathrm{mPa\,s}$ and $T=293\,\mathrm{K}$, $D_r\simeq204\,\mathrm{s^{-1}}$ and Eq.~\eqref{eq:Lambda_def} becomes
\begin{equation}
\La\simeq0.0176\,\frac{P}{1\,\mathrm{mW}}\,\frac{10^4\,\mathrm{s^{-1}}}{\gd}.
\label{eq:Lambda_numbers}
\end{equation}
The threshold $\La_c=0.8$ of a $\kappa=2$ spheroid (Sec.~\ref{sec:dyn}) is reached at $P\approx45$, $140$ and $450\,\mathrm{mW}$ for $\gd=10^4$, $3\times10^4$ and $10^5\,\mathrm{s^{-1}}$, where $\Pe\simeq49$, $147$ and $490$ and $U_0\simeq72$, $217$ and $723\,k_BT$. With $\zeta_t$ estimated from the volume-equivalent sphere, $\Wi\simeq4.7$ at threshold for all three shear rates. These powers are estimates. Laser heating, about $0.8\,\mathrm{K}$ per $100\,\mathrm{mW}$ in water at this wavelength~\cite{peterman2003laser}, lowers the viscosity, and with it the threshold power, by about $8\%$ at $10^5\,\mathrm{s^{-1}}$ (about $2.4\%$ per kelvin near $293\,\mathrm{K}$). Because the focused beams are not strictly paraxial, their lower peak intensity raises the required power by a factor of about $1.2$ for $w_0=0.6\,\mu\mathrm{m}$ and $1.5$ for $w_0=0.4\,\mu\mathrm{m}$ in the beam model of Sec.~\ref{sec:equator_exact}, which is not truncated by the aperture. Neither effect changes $\La_c$.

A deep trap alone does not guarantee that the particle stays in place. Thermal motion displaces it slightly along $y$, and the shear then carries it along $x$, out of the beam. Brownian simulations (Appendix~\ref{app:trap}) show that the particle is held longest at high shear rates, because the threshold power, and with it the trap depth, increases with $\gd$. The experiment should therefore be run near $\gd=10^5\,\mathrm{s^{-1}}$, with the trap center within about $15\,\mathrm{nm}$ of the zero-velocity plane (Table~\ref{tab:escape}). Below the threshold the power is lower and the trap weaker, so the particle escapes sooner; a tighter beam holds it longer, but increases the gradient torque. Such a shear rate also requires a narrow flow cell with fast-moving walls. These trapping estimates are accurate to order of magnitude only.

\section{Optical torque from scattering theory}\label{sec:T-matrix}

This section derives the exact torque on a finite particle, shows which parts of it survive for a linearly polarized plane wave, and identifies its exact form on the flow--gradient plane, which controls the bifurcation. The angular-momentum-flux formulation follows earlier work~\cite{XuLockTropea2008,borghese2006radiation}; similar symmetry arguments have been used before~\cite{draine1996radiativeApJ,LazarianHoang2007,nieminen2009symmetry}, and \citet{bishop2003optical} used the symmetry of the $T$-matrix to explain the sinusoidal dependence of the torque about the beam axis. For a particle of any shape this dependence is exact up to an offset and a phase~\cite{simpson2007polarization}. Here we show in addition that, for a spheroid on the flow--gradient plane, the offset and the phase are zero and the other two torque components vanish.

The time-averaged torque equals the net flux of electromagnetic angular momentum into a sphere that encloses the particle~\cite{borghese2006radiation,XuLockTropea2008}. We expand the incident and scattered fields in regular and outgoing vector spherical wave functions of order $n\ge1$ and azimuthal index $|m|\le n$, of magnetic and electric type. With the coefficients collected into vectors $\mathbf{a}$ and $\mathbf{f}$, the scattered field follows from the $T$-matrix, $\mathbf{f}=\mathsf{T}\mathbf{a}$~\cite{Mishchenko2002,Waterman1971}. The total field is an incoming wave with coefficients $\mathbf{a}/2$ plus an outgoing wave with coefficients $\tfrac12\mathsf{S}\mathbf{a}$, where $\mathsf{S}=\mathbf{I}+2\mathsf{T}$ and $\mathbf{I}$ is the identity. The torque is the difference of the two angular-momentum fluxes,
\begin{align}
\langle T_{\mathrm{opt},i}\rangle
  &= \frac{\eps_m|E_0|^2}{2k_m^3}\,
    \mathbf{a}^{\dagger}\mathsf{K}^{i}(\bp)\,\mathbf{a},
\qquad i\in\{x,y,z\},\nonumber\\
\mathsf{K}^{i}
 &= \tfrac14\bigl[\mathsf{J}^{i}-\mathsf{S}^{\dagger}\mathsf{J}^{i}\mathsf{S}\bigr],
\label{eq:torque_Tmatrix}
\end{align}
where $\mathsf{J}^i$ are the standard angular-momentum matrices, which are diagonal in $n$ and in the wave type. Their nonzero elements are $(\mathsf{J}^{z})_{nm,nm}=m$ and $(\mathsf{J}^{+})_{n,m+1;\,n,m}=\sqrt{(n-m)(n+m+1)}$, with $\mathsf{J}^{-}=(\mathsf{J}^{+})^{\dagger}$, $\mathsf{J}^{x}=\tfrac12(\mathsf{J}^{+}+\mathsf{J}^{-})$ and $\mathsf{J}^{y}=\tfrac{1}{2\mathrm{i}}(\mathsf{J}^{+}-\mathsf{J}^{-})$.  The normalization of $\mathsf{T}$ follows the standard convention~\cite{Mishchenko2002,SMARTIES}, in which $\mathsf{S}$ is unitary for a lossless particle. Equation~\eqref{eq:torque_Tmatrix} is exact for any incident field.

\subsection{Symmetry constraints and angular structure}
\label{sec:lp_selection}

Three properties restrict the torque. First, a linearly polarized plane wave carries no net angular momentum. In the laboratory frame only the coefficients with $m=\pm1$ are nonzero, and they have equal moduli, so $\mathbf{a}^{\dagger}\mathsf{J}^{i}\mathbf{a}=0$ for all $i$. Second, a lossless particle experiences no torque about its symmetry axis. For an axisymmetric particle $\mathsf{T}$ is diagonal in $m$ in the body frame, and for a lossless particle $\mathsf{S}$ is unitary. The outgoing waves therefore carry away the same angular momentum about $\bp$ as the incoming waves bring in, and $\bp\cdot\langle\bT_{\rm opt}\rangle=0$. Third, the torque is unchanged by $\be\to-\be$ and by $\bp\to-\bp$, and the configuration is symmetric under reflection in the planes normal to $\be$ and to $\bh$ whenever $\bp$ lies in, or normal to, those planes. The torque therefore vanishes, for every $ka$, when $\bp$ lies along $\be$, $\bh$ or $\bk$.

For a lossless particle, the most general torque that satisfies these constraints and is quadratic in the components of $\bp$ is a combination of $\bm{\mathcal{F}}_1=(\be\cdot\bp)(\bp\times\be)$, $\bm{\mathcal{F}}_h=(\bh\cdot\bp)(\bp\times\bh)$ and $\bm{\mathcal{F}}_k=(\bk\cdot\bp)(\bp\times\bk)$. Only two of these are independent, because $\bm{\mathcal{F}}_1+\bm{\mathcal{F}}_h+\bm{\mathcal{F}}_k=\bp\times\bp=\mathbf{0}$. We therefore write the exact torque as
\begin{align}
\langle\bT_{\rm opt}\rangle
 &=\frac{\eps_m|E_0|^2}{2}\,V
  \bigl[C_e\,\bm{\mathcal{F}}_1+C_m\,\bm{\mathcal{F}}_h+\bm{\mathcal{R}}(\bp)\bigr]\nonumber\\
 &=\frac{\eps_m|E_0|^2}{2}\,V
  \bigl[(C_e-C_m)\,\bm{\mathcal{F}}_1-C_m\,\bm{\mathcal{F}}_k+\bm{\mathcal{R}}(\bp)\bigr],
\label{eq:T2}
\end{align}
where $\bm{\mathcal{R}}$ is the remainder left by the least-squares projection of Sec.~\ref{sec:OTT_method}. For small $ka$, $C_e=C_0+O[(ka)^2]$ and $C_m=O[(ka)^2]$. Finite size thus introduces one new quadratic structure, which renormalizes the alignment toward $\be$ and adds a weak alignment toward (if $C_m<0$) or away from (if $C_m>0$) the beam axis. The $\bm{\mathcal{F}}_k$ term vanishes on the flow--gradient plane $\theta=\pi/2$. Although $\bm{\mathcal{F}}_h$ has the structure of a magnetic-dipole torque, $C_m$ also collects electric-quadrupole terms and cross terms between multipoles.

\subsection{Exact form on the flow--gradient plane}
\label{sec:equator_exact}

Because the beam propagates along the vorticity axis, $\bk$ is perpendicular to $\bp$ for every orientation on the plane $\theta=\pi/2$, and the torque there can be determined exactly for any $ka$. Write $\bp=(\cos\phi,\sin\phi,0)$ and $\hat{\boldsymbol{n}}=\hat{\boldsymbol{z}}\times\bp$. The incident field has the components $E_\parallel=E_0\cos\phi$ along $\bp$ and $E_\perp=-E_0\sin\phi$ along $\hat{\boldsymbol{n}}$. In the particle frame $(\bp,\hat{\boldsymbol n},\bk)$ only these components change with $\phi$. Since the torque is bilinear in the field,
\begin{equation}
\langle\bT_{\rm opt}\rangle
 =\cos^2\!\phi\,\bT_{\parallel\parallel}
 +\sin^2\!\phi\,\bT_{\perp\perp}
 -\sin\phi\cos\phi\,\bT_{\times},
\end{equation}
where the three vectors do not depend on $\phi$. Consider the plane spanned by $\bp$ and $\bk$ and the plane normal to $\bp$. For a field purely along $\bp$, or purely along $\hat{\boldsymbol{n}}$, both planes are symmetry planes of the configuration. No nonzero torque (a pseudovector) is compatible with both reflections, so $\bT_{\parallel\parallel}=\bT_{\perp\perp}=\mathbf{0}$. When both components are present, each reflection reverses the sign of $E_\parallel E_\perp$, so $\bT_\times$ must reverse under both. The first reflection rules out a component along $\hat{\boldsymbol{n}}$ and the second a component along $\bp$, which leaves $\bT_\times\parallel\hat{\boldsymbol{z}}$. Therefore, for every $ka$,
\begin{equation}
\langle\bT_{\rm opt}\rangle\big|_{\theta=\pi/2}
 =-\frac{\eps_m|E_0|^2}{2}\,V\,\frac{C_{\rm eq}(\kappa,ka,\eps_r)}{2}\,\sin2\phi\;\hat{\boldsymbol{z}},
\label{eq:T_equator}
\end{equation}
which defines the \emph{equatorial coefficient} $C_{\rm eq}$. On the equator $\bm{\mathcal{F}}_h=-\bm{\mathcal{F}}_1$, so $C_{\rm eq}=C_e-C_m$ up to the projection of $\bm{\mathcal{R}}$ onto $\sin2\phi$. The angular dependence is exactly $\sin2\phi$, with no higher harmonics, and the torque is parallel to $\hat{\boldsymbol{z}}$. The argument uses only the symmetry of the particle and the field, so it also holds for an absorbing particle. Since the Jeffery terms also leave $\theta=\pi/2$ invariant, the flow--gradient plane is an exact invariant set of the dynamics with the full $T$-matrix torque.

The argument does not require a plane wave. It holds for any beam with an axisymmetric profile that is linearly polarized before it is focused by axisymmetric lenses, provided that the particle is on the beam axis. 
We checked this with a coherent sum of plane waves that models an aplanatic lens. A wave that travels at an angle $\vartheta$ to the axis has the amplitude $\sqrt{\cos\vartheta}\,\exp(-\vartheta^2/\vartheta_0^2)$ per unit solid angle, and the lens rotates its polarization from $\be$ in the plane of incidence. We set $\vartheta_0=2/(k_mw_0)$ and cut the sum off at the smaller of $3.2\,\vartheta_0$ and $1.5\,\mathrm{rad}$. For $\kappa=2$, $ka=1$, $\eps_r=2.10$ and $1/e^2$ half-angles $\vartheta_0=0.43$ and $0.64\,\mathrm{rad}$ ($w_0=0.6$ and $0.4\,\mu\mathrm{m}$), the higher harmonics are below $10^{-14}$ of the first, and $C_{\rm eq}$ differs from its plane-wave value at the same focal intensity by at most $0.5\%$. For a particle $70\,\mathrm{nm}$ off the axis of the beam with $w_0=0.6\,\mu\mathrm{m}$, the equatorial torque is about $2\%$ smaller, and the terms that break the $\sin2\phi$ form are at most about $0.3\%$ of it.

\subsection{Sign of the size correction}
\label{sec:rayleigh}

As $ka\to0$, only the dipole terms survive in Eq.~\eqref{eq:torque_Tmatrix}, and the torque reduces to Eq.~\eqref{eq:Topt_master} with $C=C_0$~\cite{bohren2008absorption,simpson2007optical}. The leading correction is of order $(ka)^2$ and, in all our calculations for $\eps_r>1$, \emph{positive}: the alignment torque grows with particle size. Dynamic depolarization accounts for this sign. In the modified long-wavelength approximation~\cite{MeierWokaun1983,moroz2009depolarization}, retardation across the particle reduces the depolarizing field, and to leading order
\begin{equation}
C=C_0+\frac{k_m^2}{V^2}\bigl(\mathcal{D}_\parallel\alpha_\parallel^2
   -\mathcal{D}_\perp\alpha_\perp^2\bigr)+O\bigl((ka)^4\bigr),
\label{eq:C_mlwa}
\end{equation}
with $\mathcal{D}_j=(8\pi)^{-1}\int_V(1+\hat r_j^2)\,r^{-1}\,\mathrm{d}V$, where $\hat r_j$ is the component of the unit position vector along axis $j$. For a prolate spheroid $\mathcal{D}_\parallel>\mathcal{D}_\perp$ and $\alpha_\parallel>\alpha_\perp>0$, so $C>C_0$. Radiation reaction~\cite{Draine1988} changes the alignment torque of a lossless particle only at $O[(ka)^6]$.

Equation~\eqref{eq:C_mlwa} treats the particle as a single electric dipole, but higher multipoles contribute at the same order. Restricted $T$-matrix calculations show that coupling between the electric dipole and higher multipoles slows the increase of the torque with $ka$. For $\kappa=2$ and $\eps_r=2.10$ the coefficient of $(ka)^2$ in $C/C_0$ is $0.293$ from Eq.~\eqref{eq:C_mlwa}, but about $0.22$ for the full $T$-matrix. Equation~\eqref{eq:C_mlwa} therefore gives the correct sign but overestimates the increase by about one third. We write
\begin{equation}
C_{\rm eq}/C_0=1+g\,(ka)^2+h\,(ka)^4+O\bigl((ka)^6\bigr),
\label{eq:C_expansion}
\end{equation}
with values of $g$ given in Sec.~\ref{sec:Tmatrix_results}.

\subsection{Torque model used in this paper}
\label{sec:working_approx}

In Secs.~\ref{sec:dyn} and~\ref{sec:noise} we use the dipole form~\eqref{eq:Topt_master} with $C\equiv C_{\rm eq}(\kappa,ka,\eps_r)$. By Eq.~\eqref{eq:T_equator} this model is exact on the flow--gradient plane for every $ka$, and so are the threshold and the type of the bifurcation, which occurs on this plane. If $C_{\rm eq}<0$ the bifurcation is at $|\La|=\La_c$, but the plane then repels in this model; if $C_{\rm eq}=0$ there is no optical torque on the plane. Away from the plane the model omits a weak pull toward the beam axis, which comes from the finite size of the particle (the $\bm{\mathcal{F}}_k$ term of Eq.~\eqref{eq:T2}) and from the intensity gradient of the focused beam (Sec.~\ref{sec:trap}). With it, the optical drift is
\begin{multline}
\left.\dfrac{\mathrm{d}\bp}{\mathrm{d}\tau}\right|_{\rm opt}
 =\La\Bigl[(\be\cdot\bp)\,(\boldsymbol\delta-\bp\bp)\cdot\be\\
   +\beta\,(\hat{\boldsymbol{z}}\cdot\bp)\,
   (\boldsymbol\delta-\bp\bp)\cdot\hat{\boldsymbol{z}}\Bigr]
   +\bm{\mathcal{R}}',
\label{eq:beta_drift}
\end{multline}
where $\boldsymbol\delta$ is the identity tensor, $\beta=\beta_2+\beta_g$ with $\beta_2\equiv-C_m/(C_e-C_m)$ from the finite size and $\beta_g$ from the intensity gradient, and $\bm{\mathcal{R}}'$ is the remainder, which is of relative order $(ka)^2$ off the plane. Both the $\beta$ term and $\bm{\mathcal{R}}'$ vanish on the plane, so the equatorial fixed points do not move.

Without $\bm{\mathcal{R}}'$, Eq.~\eqref{eq:beta_drift} returns a small deviation from the plane at the azimuthally averaged rate $(1/2-\beta)\La$. We define $\beta_g$ as the decrease of this averaged rate, in units of $\La$, when the focused beam of Sec.~\ref{sec:equator_exact} replaces the plane wave. For the reference particle $\beta_2=0.025$ and $\beta_g=0.052$ for $w_0=0.6\,\mu\mathrm{m}$. The remainder $\bm{\mathcal{R}}'$ opposes the $\beta_2$ term and is of the same size, so finite size alone changes the rate of approach to the plane by only about $2\%$. The focused-beam calculation gives a cycle-averaged rate of $0.45\La$ for $w_0=0.6\,\mu\mathrm{m}$, against $0.51\La$ for a plane wave: the approach is about $10\%$ slower, almost entirely because of the intensity gradient. The stable orientation and the threshold are unaffected. We set $\beta=0$ and $\bm{\mathcal{R}}'=\mathbf{0}$ below, unless stated otherwise.

\section{Numerical evaluation of the torque coefficients}%
\label{sec:Tmatrix_numerics}

We evaluate Eq.~\eqref{eq:torque_Tmatrix} for prolate spheroids with $ka\in[0.02,1.5]$, mostly for the reference value $\eps_r=2.10$ and for the weak-contrast value $\eps_r=(1.45/1.33)^2\approx1.19$, which corresponds to silica in water at visible wavelengths.

\subsection{Method and validation}
\label{sec:OTT_method}\label{sec:validation}

The $T$-matrix is computed with SMARTIES, version 1.01~\cite{SMARTIES}, which implements the extended boundary condition method of Waterman~\cite{Waterman1971,Mishchenko2002} with the numerically stable algorithm of Somerville \emph{et al.}~\cite{Somerville2013}. The incident wave is rotated into the body frame, where $\mathsf{T}$ is diagonal in $m$, and the torque is rotated back. The largest multipole order is $n_{\max}=8$--$13$ over the range studied ($n_{\max}=12$ at $ka=1$), with $\max(40,6n_{\max})$ surface quadrature points. An independent integration of the Maxwell stress tensor over a sphere enclosing the particle agrees with Eq.~\eqref{eq:torque_Tmatrix} to a relative accuracy of $2\times10^{-11}$ for $\kappa=1.5$--$5$ and $ka=0.3$--$1.5$.

The coefficients $C_e$ and $C_m$ are obtained by a weighted least-squares fit of $C_e\bm{\mathcal{F}}_1+C_m\bm{\mathcal{F}}_h$ to the torque on a grid of $12\times24$ orientations (Gauss--Legendre nodes in $\cos\theta$, uniform in $\phi$); the relative residual measures the size of $\bm{\mathcal{R}}$. Separately, $C_{\rm eq}$ follows from the $\sin2\phi$ coefficient of the torque at 48 azimuths on the equator [Eq.~\eqref{eq:T_equator}].

\begin{figure}
    \centering
    \includegraphics[width=1\linewidth]{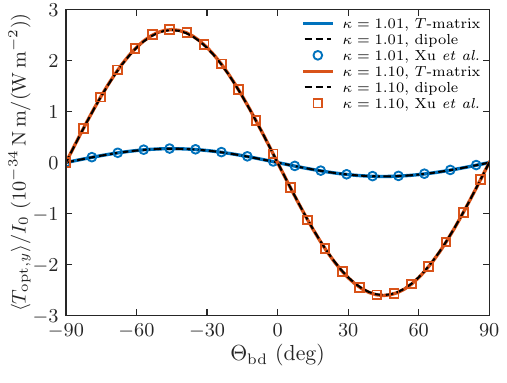}
    \caption{Comparison with Fig.~7 of Xu \emph{et al.}~\cite{XuLockTropea2008}: torque per unit intensity $\langle T_{\mathrm{opt},y}\rangle/I_0$ on polystyrene prolate spheroids ($\kappa=1.01$, $1.10$; volume-equivalent radius 10~nm) in air at $\lambda_0=0.785~\mu$m, versus the incidence angle $\Theta_{\rm bd}$ between $\bp$ and $\bk$. The sign convention is that of Xu \emph{et al.}, in which $\Theta_{\rm bd}=-\theta$ at $\phi=0$ and positive values correspond to $\phi=\pi$. Solid lines: $T$-matrix calculation; dashed lines: dipole torque, Eqs.~\eqref{eq:Topt_master} and~\eqref{eq:C0}; open symbols: values digitized from their Fig.~7 (dipole result for $\kappa=1.01$, generalized Lorenz--Mie theory for $\kappa=1.10$).}
    \label{fig:xu}
\end{figure}

We validated the calculation in three further ways. First, in the Rayleigh limit the extrapolated $C_e$ recovers the analytic coefficient $C_0$ for all $\kappa$ and $\eps_r$ tested [Fig.~\ref{fig:C0}(b)]. Second, in absolute units we reproduced Fig.~7 of Xu \emph{et al.}~\cite{XuLockTropea2008} for polystyrene spheroids in air; the computed peak torques agree with the published ones to the accuracy with which these can be read from the figure (Fig.~\ref{fig:xu}). Third, at finite size we compared $C_{\rm eq}$ with an independent discrete-dipole calculation, in which the spheroid is replaced by a cubic lattice of up to $1600$ point dipoles with the lattice-dispersion-relation polarizability~\cite{Draine1993} and the same total volume. For $\kappa=2$ and $3$ at $\eps_r=2.10$, the two methods agree to within $0.2\%$ on the growth of $C_{\rm eq}$ between $ka=0.05$ and $1$. The absolute discrete-dipole values are a few percent too small because the lattice is coarse, but this error largely cancels in the ratio.

\subsection{Results}
\label{sec:Tmatrix_results}

\begin{figure*}
\includegraphics[width=0.8\linewidth]{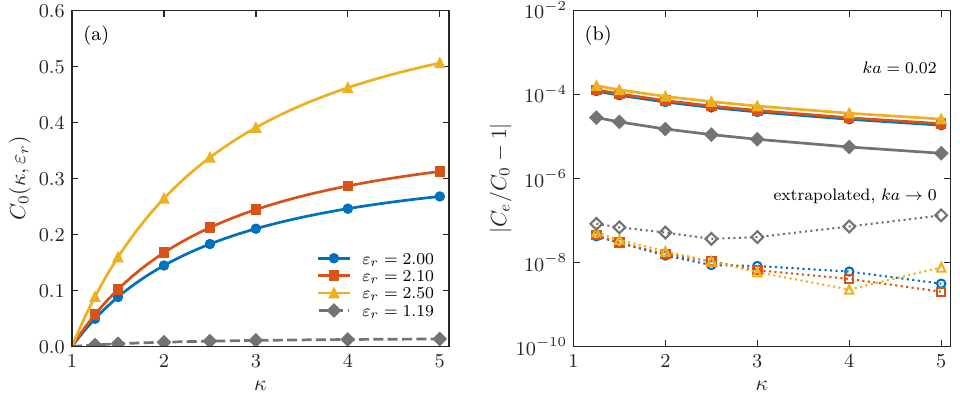}
\caption{(a) Rayleigh coefficient $C_0(\kappa,\eps_r)$: Eq.~\eqref{eq:C0} (lines) and SMARTIES at $ka=0.02$ (symbols), for $\eps_r=2.0$, $2.1$, $2.5$ and $1.19$ (silica in water). (b) Relative difference $|C_e/C_0-1|$ between the two, with colors as in (a): solid lines, $ka=0.02$; dotted lines, extrapolated to $ka\to0$.}
\label{fig:C0}
\end{figure*}

Figure~\ref{fig:C0}(a) shows the Rayleigh coefficient as a function of $\kappa$. The $T$-matrix values at $ka=0.02$ (symbols) fall on the analytic curves~\eqref{eq:C0} for every $\kappa$ and $\eps_r$. The coefficient vanishes for a sphere and increases monotonically with $\kappa$ and $\eps_r$. For weak contrast it scales as $(\eps_r-1)^2$, so for silica in water it is about 22 times smaller than for $\eps_r=2.10$. Figure~\ref{fig:C0}(b) shows the relative difference between the two. At $ka=0.02$ (solid lines) it lies between $4\times10^{-6}$ and $1.6\times10^{-4}$, which is the physical $(ka)^2$ correction and not a numerical error. Extrapolation to $ka\to0$ (dotted lines) removes this correction and leaves a difference of at most $2\times10^{-7}$, so the $T$-matrix calculation recovers the dipole result.

\begin{figure}
\includegraphics[width=1\columnwidth]{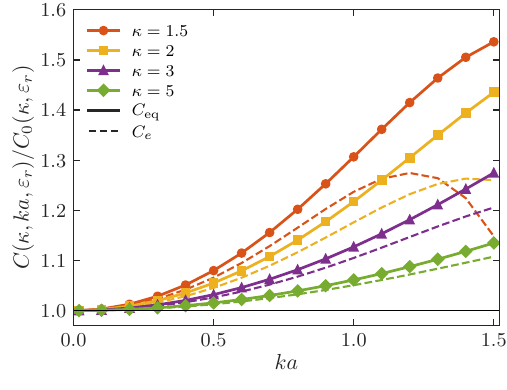}
\caption{Normalized coefficient $C/C_0$ versus $ka$ for $\eps_r=2.10$ and $\kappa\in\{1.5,2,3,5\}$. Solid lines: equatorial coefficient $C_{\rm eq}$, which enters $\La$. Dashed lines: $C_e$ from the two-term fit.}
\label{fig:Cka}
\end{figure}

Figure~\ref{fig:Cka} shows how the torque coefficients change with particle size for $\eps_r=2.10$. The equatorial coefficient $C_{\rm eq}/C_0$ rises monotonically with $ka$ for every aspect ratio. Fits of Eq.~\eqref{eq:C_expansion} over $ka\le0.6$ give $g=0.319$, $0.220$, $0.127$ and $0.062$ for $\kappa=1.5$, $2$, $3$ and $5$, and $g=0.078$ for $\kappa=2$ at $\eps_r=1.19$. The fitted $h$, which also absorbs the higher orders, is at most about $0.004$ in magnitude. The increase is largest for the least elongated particles, which at fixed $ka$ have the larger volume. The fitted $C_e$ grows more slowly, and for $\kappa=1.5$ it decreases beyond $ka\approx1.2$, because the negative $C_m$ grows in magnitude and $C_{\rm eq}\simeq C_e-C_m$ (the two sides differ by less than $3\%$). For the reference particle ($\kappa=2$, $ka=1$, $\eps_r=2.10$) $C_{\rm eq}=1.217\,C_0=0.204$, which lowers the critical laser power by $18\%$ compared with the dipole estimate. The computed equatorial profiles also confirm Eq.~\eqref{eq:T_equator}. For all $\kappa$ and $ka$ tested, the harmonics $\sin2j\phi$ with $j\ge2$ are below $10^{-14}$ of the first, and the torque components in the flow--gradient plane are below $10^{-7}$ of it.

\begin{figure*}
\includegraphics[width=0.8\linewidth]{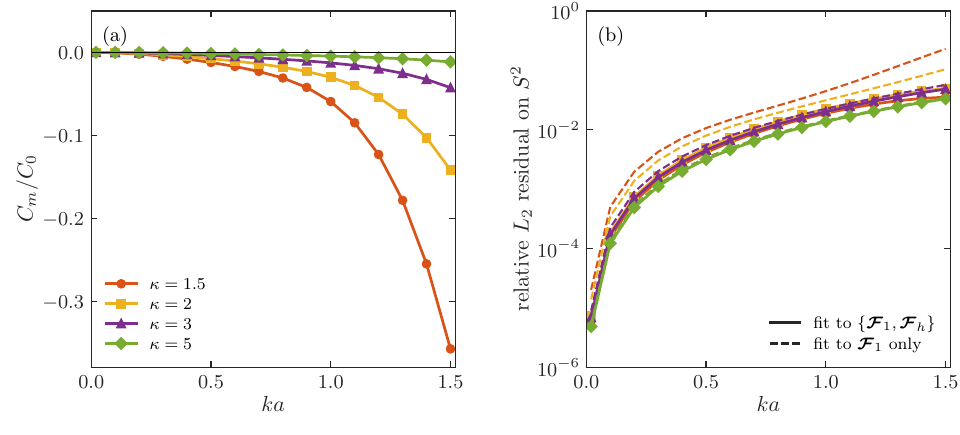}
\caption{(a) Second quadratic coefficient $C_m/C_0$ versus $ka$ for $\eps_r=2.10$. (b) Relative residual of the projection onto $\{\bm{\mathcal{F}}_1,\bm{\mathcal{F}}_h\}$ (solid) and onto $\bm{\mathcal{F}}_1$ alone (dashed), with colors as in (a).}
\label{fig:Cm}
\end{figure*}

Figure~\ref{fig:Cm}(a) shows the second quadratic coefficient $C_m$. It is negative for all sizes and aspect ratios, appears at order $(ka)^2$ and remains small for $ka\le1$. Beyond $ka\approx1$ its magnitude grows quickly for the less elongated particles. Figure~\ref{fig:Cm}(b) shows the relative residual, i.e., the fraction of the torque, root-mean-square averaged over all orientations, that a fit does not reproduce. For the two-term fit (solid) it stays below $2.5\%$ for $ka\le1$ and below $5\%$ at $ka=1.5$, so finite size changes mainly the strength of the torque and not its angular form. A fit with $\bm{\mathcal{F}}_1$ alone (dashed) is almost as good for elongated particles, but for $\kappa=1.5$ its residual reaches $23\%$ at $ka=1.5$.

\section{Rotational dynamics under competing optical and hydrodynamic torques}\label{sec:dyn}

\subsection{Approach to the flow--gradient plane and tumbling}
\label{sec:Tmatrix_implications}

Projecting Eq.~\eqref{eq:master}, with the optical drift~\eqref{eq:beta_drift} for $\bm{\mathcal R}'=\mathbf 0$, onto the spherical angles gives
\begin{subequations}\label{eq:angeq}
\begin{align}
\dot\theta &= \frac{B}{4}\sin2\theta\sin2\phi
             +\frac{\La}{2}\sin2\theta\cos^2\phi
             -\frac{\beta\La}{2}\sin2\theta, \label{eq:thetadot_beta}\\
\dot\phi   &= \frac12\left(-1+B\cos2\phi-\La\sin2\phi\right), \label{eq:phidot}
\end{align}
\end{subequations}
where the overdot denotes $\mathrm{d}/\mathrm{d}\tau$. The azimuthal equation is the Adler equation~\cite{adler1946study} for every $\theta$ between the poles: the azimuth evolves autonomously and the polar angle is slaved to it.

For $\La=0$ Eqs.~\eqref{eq:angeq} reduce to Jeffery's equations and the orbit constant is conserved. For $\La>0$ and $\beta=0$, dividing Eq.~\eqref{eq:thetadot_beta} by Eq.~\eqref{eq:phidot} and integrating along a trajectory off the plane gives the exact result
\begin{equation}
\tan\theta\,\sqrt{|\mathcal{N}(\phi)|}=\tan\theta_0\,\sqrt{|\mathcal{N}(\phi_0)|}\;e^{\La\tau/2},
\label{eq:invariant}
\end{equation}
where $\theta_0$ and $\phi_0$ are the initial angles and $\mathcal{N}(\phi)\equiv 1-B\cos 2\phi+\La\sin 2\phi=-2\dot\phi$. (An analytical solution for a linearly polarizable spheroid in a magnetic field parallel to the flow plane was given by \citet{kumaran2021dynamics}.) The generalized orbit constant on the left grows as $e^{\La\tau/2}$, independently of $B$, so every trajectory that does not start on the vorticity axis is driven toward the flow--gradient plane $\theta=\pi/2$, at the rate $\La/2$ for $\La<\La_c$. If $\mathcal{N}(\phi_0)=0$, which is possible only for $\La\ge\La_c$, the azimuth stays constant and $|\tan\theta|$ grows at one of the rates of Eq.~\eqref{eq:pole}, which are positive. An analogous result holds for a settling prolate spheroid with gravity along the vorticity axis~\cite{mishra2026orientation}. For $\beta\neq0$ the exponent becomes $(1/2-\beta)\La\tau$, so for $0<\La<\La_c$ the plane attracts if and only if $\beta<1/2$, a condition that the reference particle ($\beta\approx0.08$) satisfies by a wide margin.

Equation~\eqref{eq:invariant} proves the attraction only in the dipole limit. At finite size we computed the transverse Floquet exponent of the plane with the full plane-wave $T$-matrix torque. For $\kappa=1.5$, $2$, $3$ and $5$ at $\eps_r=2.10$, sizes up to $ka=1.5$, and $\La=0.3\La_c$ and $0.95\La_c$, it is negative in all cases and lies between $-0.29\La$ and $-0.57\La$, compared with $-0.50\La$ for the dipole torque. The plane thus attracts over the whole range studied. This does not hold at every size. At $\eps_r=2.10$ the exponent first changes sign at $ka\approx1.76$, $2.11$, $2.71$ and $3.7$ for $\kappa=1.5$, $2$, $3$ and $5$, and just above these sizes the plane repels. For $\kappa=3$ it attracts again between $ka\approx4.7$ and $5.6$. The bifurcation on the plane occurs at $\La_c$ in either case.

The vorticity-axis orientations $\theta=0,\pi$ (the poles) are fixed points for every $\La$. In the dipole model all other fixed points lie on $\theta=\pi/2$ and exist only for $\La\ge\La_c$ (Sec.~\ref{sec:adler}), so for $0<\La<\La_c$ the poles are the only fixed points. Linearizing about them gives the eigenvalues
\begin{equation}
\lambda_\pm^{\rm pole}=\frac{\La\pm\mathcal{G}_1}{2},
\qquad \mathcal{G}_1=\sqrt{B^2+\La^2-1}.
\label{eq:pole}
\end{equation}
For $\La<\La_c$, $\mathcal{G}_1$ is imaginary: the poles are centers at $\La=0$ and unstable foci for $\La>0$. For $\La\ge\La_c$ they are unstable nodes. The vorticity axis is therefore repelling for every $\La>0$, and below threshold all other trajectories converge to the equatorial limit cycle.

\begin{figure*}[t]
\centering
\includegraphics[width=\linewidth]{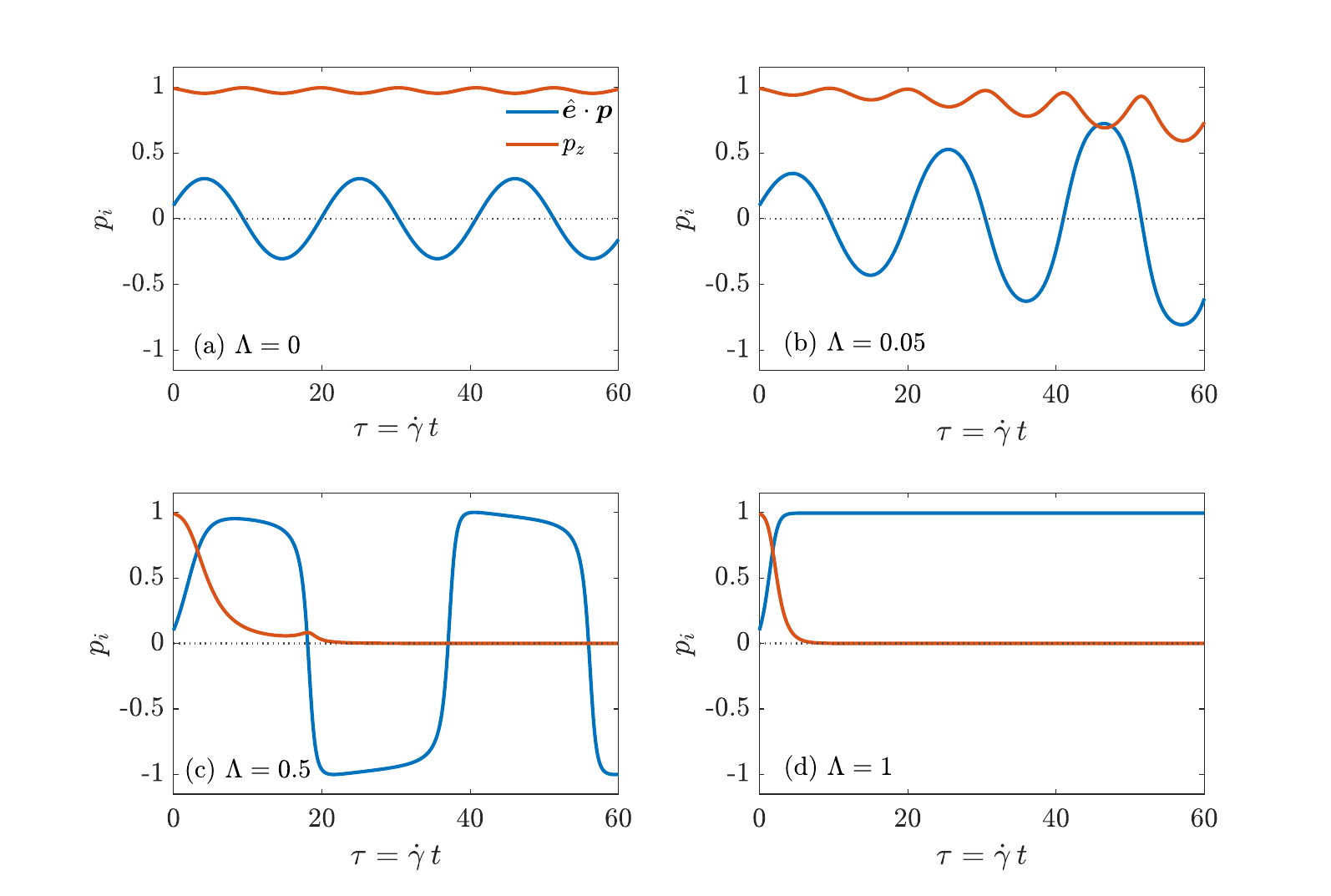}
\caption{Time evolution of $p_z$ (vorticity-axis projection, orange) and $\be\!\cdot\!\bp = p_x$ (polarization-axis projection, blue) for $\kappa=3$ ($\La_c=0.6$) and four values of $\La$, from the same initial condition, $\theta_0\approx0.141$ and $\phi_0\approx0.777$. (a) $\La=0$: Jeffery orbit. (b) $\La=0.05$: the trajectory is slowly drawn onto the flow--gradient plane. (c) $\La=0.5$: below the bifurcation; long plateaus near $\pm\be$ (bottleneck near the ghost of the saddle-node) punctuated by fast $\pi$-flips. (d) $\La=1$: locking within a few shear times.}
\label{fig:timeseries}
\end{figure*}

Equation~\eqref{eq:phidot} can be integrated in closed form~\cite{kumaran2021dynamics}. For $0\le\La<\La_c$ the time required for a full turn of the azimuth is
\begin{equation}\label{eq:tpot}
    T_{2\pi}=\frac{4\pi}{\sqrt{1-B^2-\La^2}},
\end{equation}
which reduces to the Jeffery period $2\pi(\kappa+1/\kappa)$ for $\La=0$, increases with $\La$ and diverges at $\La_c$. Because $\bp$ and $-\bp$ are equivalent, the orientation on the flow--gradient plane repeats after $T_{\pi}=T_{2\pi}/2$. We define the tumbling frequency $f$ as the number of $2\pi$ rotations per shear time,
\begin{equation}\label{eq:baromega}
    f\equiv\frac{|\langle\dot{\phi}\rangle|}{2\pi}=\frac{1}{T_{2\pi}}=\frac{\sqrt{1-B^2-\La^2}}{4\pi}.
\end{equation}
Near the threshold,
\begin{equation}
f \simeq \frac{(1-B^2)^{1/4}}{2\pi\sqrt{2}}\sqrt{\La_c - \La}.
\label{eq:Omega_exact}
\end{equation}

Figure~\ref{fig:timeseries} illustrates the dynamics for $\kappa=3$. For $\La=0$ the particle follows a Jeffery orbit. For $\La=0.05$ the oscillations of $\be\cdot\bp$ grow while $p_z$ decays slowly, as the trajectory approaches the flow--gradient plane at the rate $\La/2$. For $\La=0.5$ the motion consists of long plateaus near $\pm\be$ interrupted by rapid $\pi$-flips. For $\La=1>\La_c$ rotation stops and the particle locks at $\be\cdot\bp=0.994$, close to, but not exactly along, the polarization direction.

\subsection{Fixed points and linear stability}\label{sec:adler}

On the equator $\dot\phi=0$ gives $B\cos 2\phi-\La\sin 2\phi=1$, with the solutions
\begin{equation}\label{eq:fxpphi}
\tan\phi^{*}_{1,2}=\frac{-\La\pm\mathcal{G}_1}{1+B},
\end{equation}
defined modulo $\pi$. Here $\phi^{*}_1$ (upper sign) is the stable equilibrium and $\phi^{*}_2$ the saddle. For large $\La$, $\phi^{*}_1\simeq-(1-B)/(2\La)$: the particle lags slightly behind $\be$ and reaches $\phi^{*}=0$ only as $\La\to\infty$. These fixed points exist if and only if $B^2+\La^2\geq 1$, which fixes the bifurcation point exactly:
\begin{equation}
\La_c(\kappa) = \sqrt{1-B^2} = \frac{2\kappa}{\kappa^2+1}.
\label{eq:Lc_exact}
\end{equation}
At $\La=\La_c$ the two fixed points coalesce at $\phi_{\rm sn}=-\tfrac{1}{2}\cos^{-1}B$ on the invariant circle $\theta=\pi/2$: the transition from tumbling to locking is a saddle-node-on-invariant-circle (SNIC, or infinite-period) bifurcation. In the dipole limit this threshold coincides with the critical field strength for the arrest of rotation of an induced-dipole spheroid in shear~\cite{chaffey1964particle,sobecki2018dynamics}; Sec.~\ref{sec:T-matrix} shows that for optical forcing it remains exact at finite $ka$ once $C=C_{\rm eq}$. The threshold depends only on the particle shape; all other parameters enter through $\La$. For a sphere $C_0=0$, so $\La\equiv0$ and the particle corotates with the fluid at any laser power. By the equivalence of Sec.~\ref{sec:formulation}, the same bifurcation arrests a settling oblate spheroid~\cite{mishra2026orientation}.

\begin{figure}
    \centering
    \includegraphics[width=0.9\linewidth]{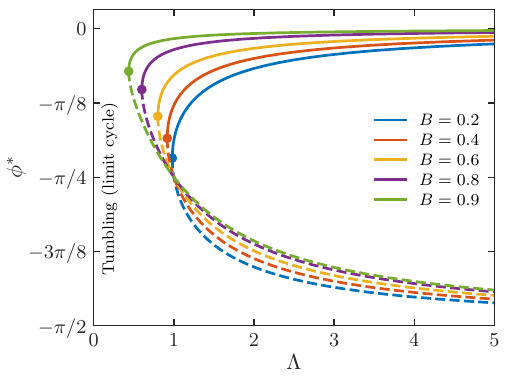}
    \caption{Equilibrium azimuth $\phi^{*}$ versus $\La$ for $B=0.2$, $0.4$, $0.6$, $0.8$ and $0.9$ ($\kappa=1.22$, $1.53$, $2$, $3$ and $4.36$). Solid lines: stable fixed points $\phi_1^*$; dashed lines: saddles $\phi_2^*$; circles: saddle-node points $(\La_c,\phi_{\rm sn})$, at which the two branches are born. For $0<\La<\La_c$ there are no equatorial fixed points and the particle tumbles on the equatorial limit cycle.}
    \label{fig:bifplot}
\end{figure}

Figure~\ref{fig:bifplot} shows the bifurcation diagram. For particles of higher aspect ratio the bifurcation occurs at smaller $\La$, and the stable branch is born closer to the polarization direction. The Jacobian $\mathbb{J}$ of Eqs.~\eqref{eq:angeq} is diagonal at the equatorial fixed points, with the eigenvalues
\begin{subequations}\label{eq:eigs}
\begin{align}
(\pi/2,\phi^{*}_1):&\quad \lambda_\theta=-\dfrac{1}{2}(\La+\mathcal{G}_1),\quad \lambda_\phi=-\mathcal{G}_1, \label{eq:eigs_node}\\
(\pi/2,\phi^{*}_2):&\quad \lambda_\theta=-\dfrac{1}{2}(\La-\mathcal{G}_1),\quad \lambda_\phi=+\mathcal{G}_1. \label{eq:eigs_saddle}
\end{align}
\end{subequations}
Since $\mathcal{G}_1<\La$, $(\pi/2,\phi^{*}_1)$ is a stable node and $(\pi/2,\phi^{*}_2)$ a saddle. Just above threshold the locked state is excitable~\cite{pedaci2011excitable}: a perturbation that carries $\phi$ past the nearby saddle triggers a full $\pi$-rotation before the particle relocks.

\begin{figure*}
\centering
\includegraphics[width=0.85\linewidth]{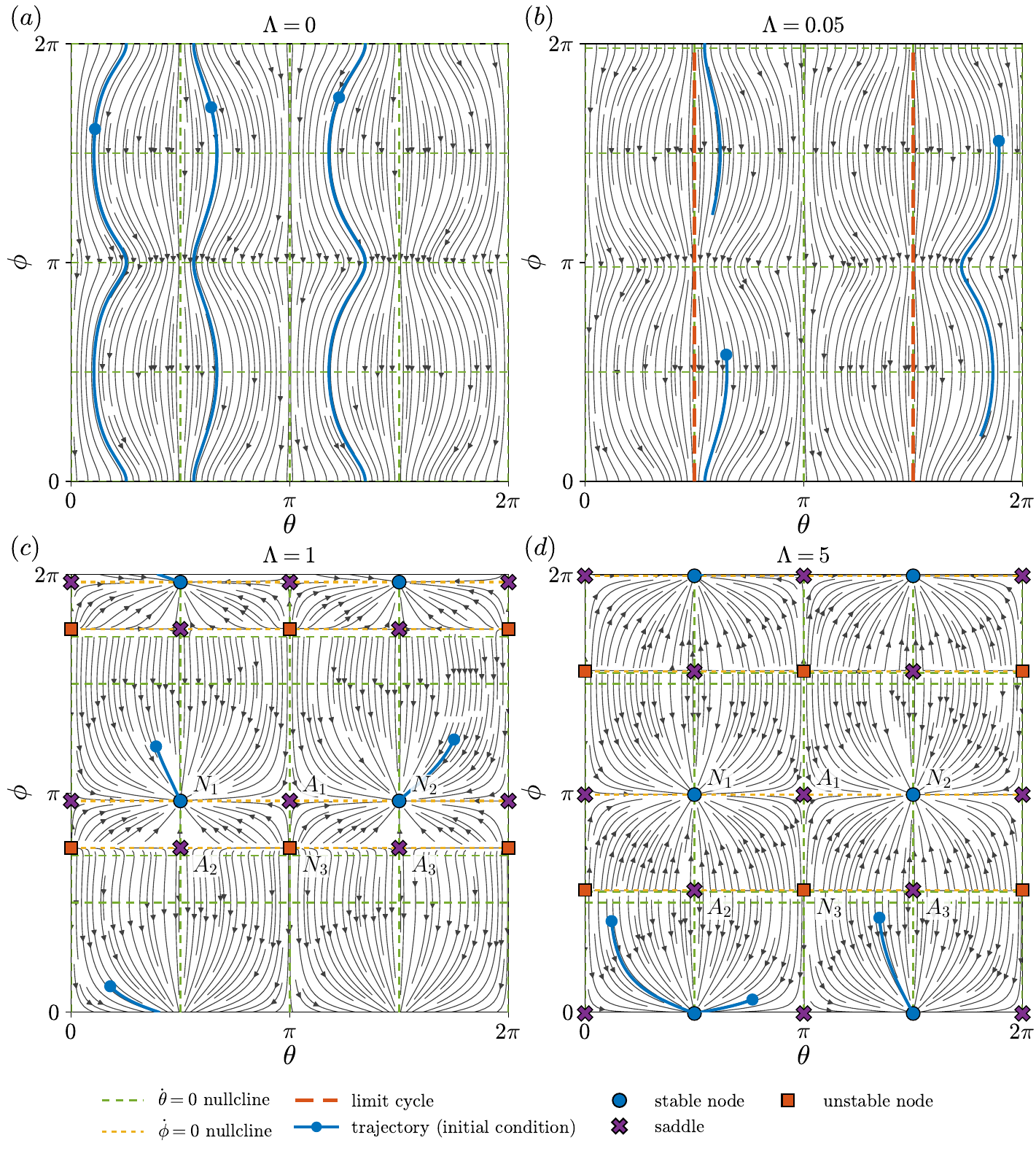}
\caption{Phase portraits in the $(\theta,\phi)$ plane for $\kappa=3$ at four values of $\La$, in the dipole limit ($\beta=0$). Labels $N_{1,2,3}$ and $A_{1,2,3}$ mark the fixed points discussed in the text. Blue circles: stable nodes; orange squares: unstable nodes; purple crosses: saddles. Blue lines are trajectories started at the blue dots; orange dashed lines mark the equatorial limit cycle; green and yellow dashed lines are the nullclines $\dot\theta=0$ and $\dot\phi=0$. (a) Jeffery rotation ($\La=0$); each initial condition lies on a closed orbit. (b)--(d) $\La=0.05$, $1$ and $5$: trajectories are drawn onto the attracting invariant circle $\theta=\pi/2$ (equivalently $3\pi/2$), on which the particle tumbles for $\La<\La_c$ and locks for $\La>\La_c$.}
\label{fig:phase}
\end{figure*}

Figure~\ref{fig:phase} shows phase portraits for $\kappa=3$. The interval $\theta\in[0,2\pi]$ covers the unit sphere twice, so $\theta=\pi/2$ and $3\pi/2$ represent head--tail-equivalent orientations. In this chart each pole is stretched into a line ($\theta=0$ or $\pi$), along which $\phi$ evolves according to Eq.~\eqref{eq:phidot}. At $\La=1$ the particle locks at an orientation that is unique up to $\bp\to-\bp$, from every initial orientation except the poles and the meridian of the saddle, with $\phi^{*}_1=0.965\pi$ and $\phi^{*}_2=3\pi/4$ (mod $\pi$). The points $N_{1}=(\pi/2,\phi^{*}_1)$ and $N_{2}=(3\pi/2,\phi^{*}_1)$ are stable nodes, with eigenvalues $(-0.9,-0.8)$, and $A_{2}=(\pi/2,\phi^{*}_2)$ and $A_{3}=(3\pi/2,\phi^{*}_2)$ are saddles, with eigenvalues $(-0.1,0.8)$. On the line $\theta=\pi$ the single unstable pole appears as a saddle $A_{1}=(\pi,\phi^{*}_1)$ and an unstable node $N_{3}=(\pi,\phi^{*}_2)$. At $\La=5$ the picture is the same, with $\phi^{*}_1=0.994\pi$ and $\phi^{*}_2=0.557\pi$; the lines $\phi=\phi^{*}_2$ (mod $\pi$) separate the basins of $\phi^{*}_1$ and $\phi^{*}_1+\pi$.

These portraits hold for $\beta=0$. A pull toward the beam axis does not move the stable nodes or make them unstable, but it changes the type of the unstable fixed points at large $\La$, because the alignment torque vanishes when $\bp\perp\be$. With $\bm{\mathcal R}'=\mathbf 0$ and $0<\beta<1/2$ it adds $\beta\La$ to $\lambda_\theta$ in Eqs.~\eqref{eq:eigs} and $-\beta\La$ to the pole eigenvalues~\eqref{eq:pole}. The poles become saddles and the equatorial saddles become unstable nodes when $\La$ exceeds
\begin{equation}
\La_*=\frac{\La_c}{2\sqrt{\beta(1-\beta)}} .
\label{eq:Lambda_star}
\end{equation}
With the full plane-wave $T$-matrix torque, for $\kappa=2$, $\eps_r=2.10$ and $ka=1$, the two changes occur at the slightly different values $\La=2.35$ and $2.42$ [Eq.~\eqref{eq:Lambda_star} with $\beta=\beta_2$ gives $2.57$]. For $\La$ in this interval, four more unstable nodes lie between the poles and the plane; at $\La=2.38$ one lies at $(\theta,\phi)=(0.665,-1.224)$, and the others are its images under $\bp\to-\bp$ and reflection in the plane. With the gradient torque included, $\beta\approx0.08$ and $\La_*\approx1.5$. The attractors do not change. We integrated Eq.~\eqref{eq:master} with the full plane-wave $T$-matrix torque for the same particle from eight random initial orientations at each of $\La=0.3$, $0.78$, $0.82$, $1.5$ and $4$. Every trajectory reached the flow--gradient plane, and for $\La>\La_c$ it locked at $\phi_1^*$.

\section{Effect of Brownian motion}\label{sec:noise}

For the submicron particles for which $\La=O(1)$, thermal agitation is not negligible, since $\Pe=\gd/D_r$ is only $50$--$500$ in the operating window of Sec.~\ref{sec:parameters}. We treat rotational Brownian motion through the orientation Langevin equation and through the equivalent Fokker--Planck equation. We keep the torque model of Sec.~\ref{sec:working_approx} with $\beta=0$. Noise carries the particle off the flow--gradient plane, where the $\beta$ term acts, so we checked this simplification with Fokker--Planck solutions for the reference particle at $\Pe=49$, $147$ and $490$ and $\La=0.4$, $0.8$ and $1.2$. Retaining the $\beta$ term, with $\beta=0.08$, changes the tumbling frequency by less than $0.1\%$ for $\La\le\La_c$ and the alignment by at most $1\%$. Its main effect is to broaden the distribution about the flow--gradient plane, with $\langle p_z^2\rangle$ increasing by $10$--$24\%$.

\subsection{Langevin equation}\label{sec:langevin}

Thermal agitation exerts a rapidly fluctuating torque $\bT^{B}(t)$ on the particle, with zero mean and a strength fixed by the fluctuation--dissipation theorem:
\begin{equation}
\langle \bT^{B}(t)\rangle = \boldsymbol{0},\qquad
\langle T^{B}_i(t)\,T^{B}_j(t')\rangle = 2k_BT\,\zeta_{ij}\,\delta(t-t'),
\label{eq:fdt}
\end{equation}
where $k_BT$ is the thermal energy (Sec.~\ref{sec:trap}) and $\boldsymbol{\zeta}=\zeta_\parallel\bp\bp+\zeta_\perp(\boldsymbol\delta-\bp\bp)$ the rotational resistance tensor, with $\zeta_\parallel=8\pi\mu a^{3}X_C$, where $X_C(\kappa)$ is the axial resistance function, and $\zeta_\perp=8\pi\mu a^{3}Y_C$. Spin about the symmetry axis does not change $\bp$, so orientational diffusion is governed by the transverse rotational diffusivity $D_r$ alone~\cite{perrin1934mouvement}, and the rotational P\'eclet number is
\begin{equation}
\Pe \equiv \frac{\gd}{D_r},\qquad D_r = \frac{k_BT}{8\pi\mu a^{3}Y_C}.
\label{eq:Pe_def}
\end{equation}
The random thermal torque rotates $\bp$. In It\^{o} form and scaled with the shear rate, the orientation obeys~\cite{talbot2024exploring}
\begin{equation}
\mathrm{d}\bp = \left[\boldsymbol{\mathcal{F}}-\frac{2}{\Pe}\bp\right]\mathrm{d}\tau
   + \sqrt{\frac{2}{\Pe}}\,(\boldsymbol\delta-\bp\bp)\!\cdot\!\mathrm{d}\boldsymbol W,
\label{eq:langevin}
\end{equation}
where $\boldsymbol{\mathcal{F}}$ is the deterministic rate of change defined in Eq.~\eqref{eq:master}, $\boldsymbol{W}$ is a three-dimensional Wiener process, and the drift $-2\bp/\Pe$ preserves $|\bp|=1$. In spherical angles~\cite{talbot2024exploring,mishra2026orientation},
\begin{subequations}\label{eq:ang_langevin}
\begin{align}
\mathrm{d}\theta &= \Bigl[\dot\theta_{\rm det}+\frac{\cot\theta}{\Pe}\Bigr]\mathrm{d}\tau+\sqrt{\frac{2}{\Pe}}\;\mathrm{d}W_\theta, \label{eq:ang_theta}\\
\mathrm{d}\phi &= \dot\phi_{\rm det}\,\mathrm{d}\tau+\sqrt{\frac{2}{\Pe}}\,\frac{\mathrm{d}W_\phi}{\sin\theta}, \label{eq:ang_phi}
\end{align}
\end{subequations}
where $\dot\theta_{\rm det}$ and $\dot\phi_{\rm det}$ are the right-hand sides of Eqs.~\eqref{eq:angeq} with $\beta=0$, and $W_\theta$ and $W_\phi$ are independent Wiener processes. The azimuthal equation has no noise-induced drift. We define the mean angular velocity about the vorticity axis by the mean drift, which is $2\pi$ times the probability current across a meridian:
\begin{equation}
\langle\dot\phi\rangle=\tfrac12\bigl(-1+B\langle\cos2\phi\rangle-\La\langle\sin2\phi\rangle\bigr).
\label{eq:mean_phidot}
\end{equation}
At any finite $\Pe$ the noise makes the trajectory wander across the Jeffery orbits, and the long-time statistics lose all memory of the initial orientation. For $\La=0$ this is the picture of Leal and Hinch~\cite{leal1971effect,hinch1972effect}, in which weak noise diffuses slowly over $C_J$ on the $O(\Pe)$ time scale.

\subsubsection{Numerical method}\label{sec:langevin_method}

We integrate the Cartesian components of $\bp$. In each step $\Delta\tau$ the deterministic drift is advanced by one fourth-order Runge--Kutta step, and the noise is applied as an exact rotation of $\bp$ about a random vector whose components are independent Gaussian variables of variance $2\Delta\tau/\Pe$. This scheme discretizes the equivalent Stratonovich form of Eq.~\eqref{eq:langevin}. The rotation preserves $|\bp|$ exactly, and a Runge--Kutta step changes it by less than $10^{-13}$. Without noise it reproduces the Jeffery period to a relative accuracy better than $2\times10^{-5}$ at $\Delta\tau=10^{-2}$. We use $\Delta\tau=2.5\times10^{-3}$, for which the time-step error of the alignment, estimated from the Fokker--Planck solution, is at most about $5\times10^{-4}$.

We compute the alignment, i.e., the time average of $|\be\cdot\bp|=|p_x|$, which equals $1/2$ for an isotropic distribution and $1$ for perfect locking along $\be$, and the tumbling frequency $f=|\langle\dot\phi\rangle|/2\pi$ from the accumulated winding of the azimuth, for which the increment in each time step is taken in $(-\pi,\pi]$. For the ensemble averages, $\La$ is varied from $0$ to $1.5$ in steps of $0.025$. At each $(\La,\Pe)$ we use $2\times 10^6$ realizations with initial orientations uniform on $S^2$. For $\Pe=1$, $10$, $10^{2}$ and $10^{3}$, we discard a transient of $20$, $50$, $300$ and $1500$ shear times and average over $\tau_w=200$, $300$, $600$ and $1500$ shear times, respectively.

\subsubsection{Results}\label{sec:langevin_results}

\begin{figure*}
    \centering
    \includegraphics[width=0.94\linewidth]{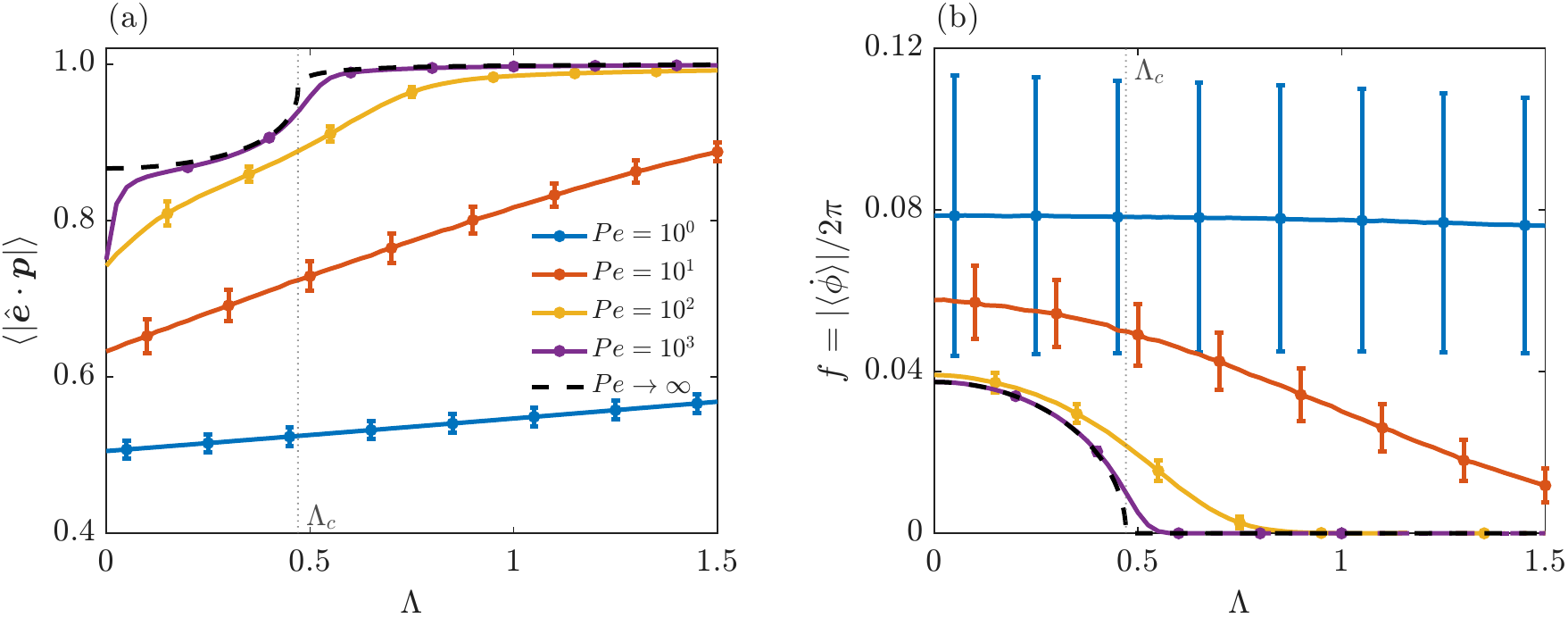}
    \caption{Langevin results for $\kappa=4$ ($\La_c=8/17$): (a) long-time, ensemble-averaged alignment $\langle|\be\cdot\bp|\rangle$ and (b) tumbling frequency $f=|\langle\dot\phi\rangle|/2\pi$ versus $\La$. Solid lines: $\Pe=1$, $10$, $10^{2}$ and $10^{3}$; dashed line: deterministic limit $\Pe\to\infty$ at fixed $\La>0$; dotted vertical line: $\La_c$. Error bars, drawn with a symbol at intervals of $0.2$ in $\La$ and staggered between the curves, denote $\pm1$ standard deviation of the single-realization time averages.}
    \label{fig:main}
\end{figure*}

Single stochastic trajectories on $S^2$ are shown in Appendix~\ref{app:trajectories}. Figure~\ref{fig:main} presents the ensemble-averaged alignment and tumbling frequency across the bifurcation. At any finite $\Pe$ both quantities vary smoothly with $\La$, with no transition at $\La_c$, and approach the deterministic curves only gradually as $\Pe$ increases. At $\Pe=10^{3}$ the frequency follows the deterministic curve up to $\La\simeq0.4$, retains the value $f=0.0101$ at $\La_c$, about a quarter of its value at $\La=0$, and becomes negligible only for $\La\gtrsim0.6$. At $\Pe=10^{2}$ the rounding extends over $0.3\lesssim\La\lesssim1$, with $f(\La_c)=0.0218$, whereas at $\Pe=10$ no trace of the bifurcation remains. The two values at $\La_c$ are from the Fokker--Planck solution of Sec.~\ref{sec:fokker}. At $\Pe=1$ the frequency stays close to the weak-flow limit $1/4\pi$ (Sec.~\ref{sec:smallPe}), and the alignment rises only from $0.505$ to $0.568$. The scaling law of Sec.~\ref{sec:rounding} describes the rounding of the frequency near threshold at large $\Pe$.

Noise increases the tumbling frequency at every $\La$ [Fig.~\ref{fig:main}(b)], since it shortens the long residence near $\pm\be$, as reported for $\La=0$ by Talbot \emph{et~al.}~\cite{talbot2024exploring}. In addition, the limits $\La\to0$ and $\Pe\to\infty$ do not commute: the deterministic alignment tends to $0.867$ as $\La\to0^+$, the average over the equatorial Jeffery orbit, whereas at $\La=0$ and $\Pe=10^{3}$ it is $0.750$, close to the average $0.751$ over the Leal--Hinch distribution of orbits~\cite{leal1971effect,hinch1972effect}. The curves at large $\Pe$ therefore rise steeply at small $\La$, where the optical confinement rate $\La/2$ competes with diffusion across orbits. The frequency remains continuous in this limit because $\dot\phi_{\rm det}$ is independent of $\theta$.

The error bars in Fig.~\ref{fig:main} denote the spread of single-realization time averages, not the uncertainty of the means. The frequency scatters most at $\Pe=1$, where the azimuthal winding is dominated by diffusion, and, at $\Pe=10^{3}$, just above $\La_c$, where the rotation is slow and intermittent; deep in the locked state both the frequency and its scatter become negligible. At $\Pe=1$ the scatter also grows slowly as the time step decreases, because in the limit $\Delta\tau\to0$ the winding angle of a diffusing orientation about a pole has neither a mean nor a finite variance~\cite{baudoin2017stochastic,baudoin2024law}. The mean drift of Eq.~\eqref{eq:mean_phidot}, which defines $f$, stays finite. The frequency sampled from the winding is lower than this by only about $10^{-4}$ for our time step at $\Pe=1$. The alignment scatters most at $\La=0$ and large $\Pe$ ($0.044$ at $\Pe=10^{3}$), owing to the slow diffusion of $C_J$, and a weak optical torque reduces this scatter, to below $3\times10^{-4}$ deep in the locked state.

\subsection{Fokker--Planck equation for the orientation distribution}\label{sec:fokker}

The orientation distribution function (ODF) $\psi(\bp,\tau)$ is normalized on $S^2$,
\begin{equation}
\int_0^{2\pi}\!\!\int_0^{\pi}\psi\,\sin\theta\,\mathrm{d}\theta\,\mathrm{d}\phi=1,
\label{eq:fp_norm}
\end{equation}
and obeys the Fokker--Planck equation equivalent to Eq.~\eqref{eq:langevin}~\cite{risken1996fokker,doi1986theory,brenner1974transport}. Its steady solution is unique at any finite $\Pe$ and satisfies
\begin{equation}
\nabla_s^{2}\psi-\Pe\,\nabla_s\!\cdot\!\bigl(\boldsymbol{\mathcal{F}}\psi\bigr)=0 ,
\label{eq:fp_steady}
\end{equation}
where $\nabla_s=(\boldsymbol\delta-\bp\bp)\cdot\partial/\partial\bp$ is the surface gradient on $S^2$. The drift is a rigid rotation plus a surface gradient~\cite{brenner1974transport,mishra2026orientation},
\begin{equation}
\boldsymbol{\mathcal{F}}=\tilde{\bO}_\infty\times\bp+\nabla_s\mathcal{X},\qquad
\mathcal{X}(\bp)=\frac{B}{2}\,p_xp_y+\frac{\La}{2}\,p_x^{2}.
\label{eq:potential}
\end{equation}
Without the rotation $\tilde{\bO}_\infty$ the steady solution would be the Boltzmann distribution $\psi\propto\exp(\Pe\,\mathcal{X})$, with zero probability flux. The vorticity breaks detailed balance and sustains a probability current around the vorticity axis, the stochastic counterpart of tumbling.

\subsubsection{Weak-flow limit, \texorpdfstring{$\Pe\to0$}{Pe -> 0}}\label{sec:smallPe}

For $\Pe\ll1$ at fixed $\La$ a regular expansion of Eq.~\eqref{eq:fp_steady} about the isotropic state gives~\cite{mishra2026orientation}
\begin{equation}
\psi=\frac{1}{4\pi}\Bigl\{1+\frac{\Pe}{2}\Bigl[B\,p_xp_y+\La\Bigl(p_x^{2}-\frac13\Bigr)\Bigr]\Bigr\}+O(\Pe^{2}).
\label{eq:smallPe}
\end{equation}
To first order in $\Pe$, Eq.~\eqref{eq:smallPe} coincides with the expansion of the Boltzmann-type distribution $\psi\propto\exp(\Pe\,\mathcal{X})$, which would be exact if the drift were purely of gradient form. The shear then enters only through $B\,p_xp_y$, which places the maximum of the ODF on the extensional axis $\phi=\pi/4$~\cite{hinch1972effect,talbot2024exploring}, and the optical torque only through $\La(p_x^2-1/3)$, which displaces it toward $\be$. Averaging over this distribution gives $\langle|\be\cdot\bp|\rangle=\tfrac12+\La \Pe/24$, $\langle\cos2\phi\rangle=\La \Pe/12$ and $\langle\sin2\phi\rangle=B\Pe/12$, each with an error of $O(\Pe^{2})$, so that the shear and optical contributions to Eq.~\eqref{eq:mean_phidot} cancel identically at $O(\Pe)$ and
\begin{equation}
\langle\dot\phi\rangle=-\frac12+O(\Pe^{2}).
\label{eq:talbot_limits}
\end{equation}
In the diffusion-dominated limit the particle therefore rotates, on average, with the angular velocity of the fluid, and $f\to1/4\pi$ as $\Pe\to0$, independently of its shape and of the optical torque; these affect the mean rotation rate only at $O(\Pe^{2})$. For $\La=0$ this recovers the result of Talbot \emph{et~al.}~\cite{talbot2024exploring}.

\subsubsection{Strong-flow limit, \texorpdfstring{$\Pe\to\infty$}{Pe -> infinity}}\label{sec:largePe}

For $\La \Pe\gg1$ the ODF concentrates on the deterministic attractor, which lies on the equator (Sec.~\ref{sec:dyn}), and its structure follows from the dynamics linearized about that attractor~\cite{mishra2026orientation}. Writing $\theta=\pi/2+\eta$ with $|\eta|\ll1$, Eq.~\eqref{eq:ang_theta} reduces to an Ornstein--Uhlenbeck process whose restoring rate depends on the position on the equator,
\begin{equation}
\mathrm{d}\eta=-\lambda(\phi)\,\eta\,\mathrm{d}\tau+\sqrt{\frac{2}{\Pe}}\,\mathrm{d}W_\theta,
\label{eq:eta_OU}
\end{equation}
\begin{equation}
\lambda(\phi)=\frac{B}{2}\sin2\phi+\La\cos^{2}\phi.
\label{eq:lambda_phi}
\end{equation}
The ODF is therefore locally Gaussian in $\eta$, with a variance $\sigma^{2}(\phi)/\Pe$ governed by
\begin{equation}
\dot\phi\,\frac{\mathrm{d}\sigma^{2}}{\mathrm{d}\phi}=-2\lambda(\phi)\,\sigma^{2}+2 .
\label{eq:floquet}
\end{equation}
The mean restoring rate is of order $\La$, so the probability is confined to a band of angular width $O[(\La \Pe)^{-1/2}]$ about the flow--gradient plane, on both sides of the bifurcation.

In the tumbling state, $\La<\La_c$, the azimuth traverses the equatorial limit cycle at the Adler velocity, and the density along the band is inversely proportional to its magnitude,
\begin{equation}
\psi(\tfrac{\pi}{2}+\eta,\phi)\simeq\frac{\rho(\phi)}{2}\,\frac{\sqrt{\Pe}}{\sqrt{2\pi}\,\sigma(\phi)}\,\exp\Bigl[-\frac{\Pe\,\eta^2}{2\sigma^2(\phi)}\Bigr],
\label{eq:psi_cycle}
\end{equation}
where $\rho(\phi)=1/(T_\pi|\dot\phi|)$ is normalized on $0\le\phi<\pi$, $T_\pi=2\pi/\sqrt{1-B^{2}-\La^{2}}$ is the time for a rotation by $\pi$, and the factor $1/2$ accounts for the antipodal half of the band. Although $\lambda(\phi)$ changes sign along the cycle, as the strain alternately compresses the band toward the equator and stretches it away, its average over one period equals $\La/2$, consistent with the transverse Floquet exponent $-\La/2$ of Sec.~\ref{sec:dyn}; Eq.~\eqref{eq:floquet} therefore admits a unique periodic solution, and the band retains a finite width. The probability per unit azimuth is largest where the rotation is slowest, near the ghost of the saddle-node and hence close to $\be$.

In the locked state, $\La>\La_c$, the ODF consists of two antipodal Gaussian peaks, centered on the stable node $(\pi/2,\phi_1^*)$ and on its image, each carrying half of the probability. Since the Jacobian at the node is diagonal, with eigenvalues $\lambda_\theta=-(\La+\mathcal{G}_1)/2$ and $\lambda_\phi=-\mathcal{G}_1$ [Eq.~\eqref{eq:eigs_node}], the Lyapunov equation $\boldsymbol{\mathsf{A}}_J\boldsymbol{\Sigma}+\boldsymbol{\Sigma}\boldsymbol{\mathsf{A}}_J^{T}=2\boldsymbol\delta$, with $\boldsymbol{\mathsf{A}}_J=-\mathbb{J}$, gives the scaled covariance $\boldsymbol{\Sigma}=\mathrm{diag}\,[2/(\La+\mathcal{G}_1),\,1/\mathcal{G}_1]$ of $(\eta,\phi-\phi_1^*)$. The height of each peak, which grows linearly with $\Pe$, follows as
\begin{equation}
4\pi \psi_{\max}\simeq\frac{\Pe}{\sqrt{\det\boldsymbol{\Sigma}}}=\Pe\sqrt{\frac{(\La+\mathcal{G}_1)\,\mathcal{G}_1}{2}} .
\label{eq:delta2}
\end{equation}
Very close to $\La_c$, in the range of Eq.~\eqref{eq:smear_width}, neither this estimate nor Eq.~\eqref{eq:psi_cycle} holds, because diffusion along the band is then as important as the drift.

In the settling problem with gravity along the flow or the velocity-gradient axis the equator attracts only for oblate spheroids, whereas for prolate spheroids the vorticity pole remains the attractor on both sides of the bifurcation~\cite{mishra2026orientation}. In the dipole model of the optical problem the attractor lies on the equator on both sides of $\La_c$ for every $\kappa>1$, as for an oblate settling spheroid. The bifurcation is therefore manifested not in the location of the probability on the sphere but in its distribution along the band. This distribution changes from the continuous density~\eqref{eq:psi_cycle}, which carries the tumbling current, to two compact peaks. For $\La=0$ there is no confinement, and the ODF tends instead to the broad Leal--Hinch distribution over the Jeffery orbits~\cite{leal1971effect,hinch1972effect}; as in the settling problem, the limits $\Pe\to\infty$ and $\La\to0$ do not commute.

\subsubsection{Spherical-harmonic solution}\label{sec:fp_method}

At arbitrary $\Pe$ the ODF is expanded in spherical harmonics~\cite{mishra2026orientation,talbot2024exploring},
\begin{equation}
\psi(\theta,\phi)=\frac{1}{4\pi}\sum_{n=0}^{N}\sum_{m=0}^{n}\bigl[a_n^m\cos m\phi+b_n^m\sin m\phi\bigr]P_n^m(\cos\theta),
\label{eq:sh_expansion}
\end{equation}
where $N$ is the truncation order and $P_n^m$ are the associated Legendre functions, the spherical harmonics being eigenfunctions of $\nabla_s^2$ with eigenvalue $-n(n+1)$. In spherical angles the advection term of Eq.~\eqref{eq:fp_steady} is $\nabla_s\!\cdot\!(\boldsymbol{\mathcal{F}}\psi)=\hat\Omega(\psi)+\La\,\hat X(\psi)$, with
\begin{subequations}\label{eq:fp_ops}
\begin{align}
\hat\Omega(\psi)&=B\Bigl[\frac{\sin\phi\cos\phi}{\sin\theta}\frac{\partial}{\partial\theta}\bigl(\psi\sin^{2}\theta\cos\theta\bigr)-\frac{\partial}{\partial\phi}\bigl(\psi\sin^{2}\phi\bigr)\Bigr]\nonumber\\
&\quad+\frac{B-1}{2}\frac{\partial \psi}{\partial\phi},\\
\hat X(\psi)&=\bigl[(2\cos^{2}\theta-\sin^{2}\theta)\cos^{2}\phi-\cos2\phi\bigr]\psi\nonumber\\
&\quad+\sin\theta\cos\theta\cos^{2}\phi\,\frac{\partial \psi}{\partial\theta}-\frac{\sin2\phi}{2}\frac{\partial \psi}{\partial\phi}.
\end{align}
\end{subequations}
Projection of Eq.~\eqref{eq:fp_steady} onto this basis yields a sparse linear system: since $\boldsymbol{\mathcal{F}}$ is built from a second-rank tensor, the operators~\eqref{eq:fp_ops} couple a mode $(n,m)$ only to modes with $n'\in\{n,n\pm2\}$ and $m'\in\{m,m\pm2\}$. Head--tail symmetry, $\psi(-\bp)=\psi(\bp)$, requires even $n$, and reflection symmetry about the flow--gradient plane requires even $n+m$, so only even $n$ and $m$ are retained; the identically satisfied $(0,0)$ equation is replaced by the normalization~\eqref{eq:fp_norm}. The matrix elements are generated in orthonormal complex harmonics $Y_n^m$ from the recurrence relations of $P_n^m$ (those of $\hat X$ in the real basis of Eq.~\eqref{eq:sh_expansion} are listed in Table~2 of \citet{mishra2026orientation}), or equivalently by Gauss--Legendre projection of Eqs.~\eqref{eq:fp_ops}, which is exact for the polynomial integrands involved. Averages are computed by Gauss--Legendre quadrature in $\cos\theta$ and the trapezoidal rule in $\phi$.

Since the ODF varies on the angular scale $\Pe^{-1/2}$ at large $\Pe$ [Eqs.~\eqref{eq:psi_cycle} and~\eqref{eq:delta2}], the truncation must grow as $N\propto \Pe^{1/2}$; an even $N\ge 8\,\Pe^{1/2}$ is used ($N=80$ and $260$ at $\Pe=10^{2}$ and $10^{3}$; the rule requires $N\ge440$ at $\Pe=3000$). For $\Pe\ge1$ and up to threshold, doubling $N$ changes the tumbling frequency by less than one part in $10^{9}$, and $\langle|\be\cdot\bp|\rangle$, whose integrand has a kink, by less than one part in $10^{6}$. Far in the locked state the frequency is exponentially small and its relative error is larger ($2\%$ at $\Pe=10^{2}$ and $\La=1.5$, where $f\approx10^{-11}$). The computed $4\pi\psi$ is non-negative to within $2\times10^{-8}$, and rotation rates below about $10^{-15}$ are not resolved in double precision. The implementation was verified in three ways. First, the residual of Eq.~\eqref{eq:fp_steady}, evaluated on an angular grid with the operators~\eqref{eq:fp_ops}, is below $10^{-7}$ of $\nabla_s^2\psi$ in the root mean square over the sphere for $\kappa=4$, $\Pe=1$--$3000$ and $\La\le1$. Second, for $\Pe\le0.04$ and $\La\le1.5$ the solution agrees with the first-order result~\eqref{eq:smallPe} to a relative root-mean-square difference below $10^{-4}$, and the mean rotation rate agrees with the limit~\eqref{eq:talbot_limits} to the same accuracy. Third, for $\La=0$ the mean rotation rate tends to $-1/2$ as $\Pe\to0$ and to $-\sqrt{1-B^{2}}/2$ as $\Pe\to\infty$, the limits of Talbot \emph{et~al.}~\cite{talbot2024exploring}.
The Langevin results of Fig.~\ref{fig:main} also agree with the Fokker--Planck values to within $1.4\times10^{-3}$ for the alignment and $2.3\times10^{-3}$ for the frequency (at $\Pe=1$), with root-mean-square deviations of at most $1.8$ and $1.2$ standard errors of the mean for the alignment and the frequency, respectively. The largest deviations of the alignment in units of the standard error, up to about $4.5$, occur in the locked state ($\La\gtrsim1.1$, $\Pe\ge10^{2}$), where the spread of the alignment is so small that differences of at most $5\times10^{-5}$, comparable to the time-step error of the Langevin scheme, become detectable.

\begin{figure*}
    \centering
    \includegraphics[width=0.82\linewidth]{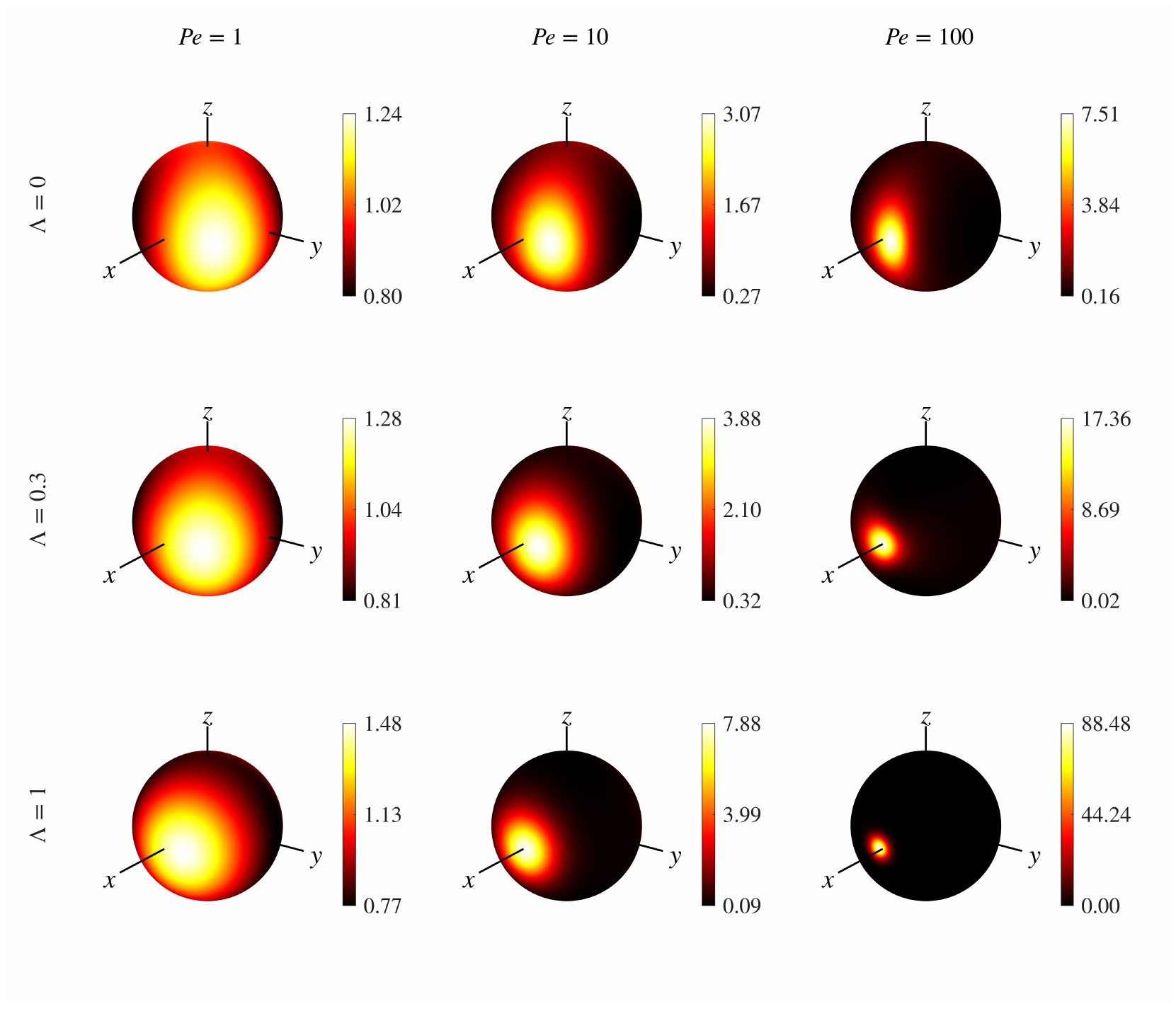}
    \caption{Steady orientation distribution function, plotted as $4\pi\psi$ on the unit sphere, from the Fokker--Planck equation~\eqref{eq:fp_steady} for $\kappa=4$. Columns: $\Pe=1$, $10$ and $100$; rows: $\La=0$, $0.3$ and $1$. Each panel has its own linear color scale, which runs from the smallest to the largest plotted value of $4\pi\psi$; an isotropic distribution has $4\pi\psi=1$.}
    \label{fig:fp_spheres}
\end{figure*}

Figure~\ref{fig:fp_spheres} shows the steady ODF for several values of $\La$ and $\Pe$. At $\Pe=1$ the distribution is nearly isotropic; for $\La=0$ its maximum lies close to the extensional axis $\phi=\pi/4$, as predicted by the term $B\,p_xp_y$ of Eq.~\eqref{eq:smallPe}, and the optical torque displaces it toward $\be$. As $\Pe$ increases at $\La=0$ the maximum sharpens and rotates toward the flow direction, but the distribution remains broad in the polar direction: at $\Pe=100$ it forms an elongated ridge extending well away from the equator ($4\pi\psi>0.15$ everywhere), which is close to the Leal--Hinch distribution over Jeffery orbits~\cite{leal1971effect,hinch1972effect}. The optical torque removes this ridge. Below the threshold ($\La=0.3$, $\Pe=100$) the probability is concentrated in an equatorial band, with a maximum near $\be$ and a tail that carries the tumbling current [Eq.~\eqref{eq:psi_cycle}]. Above it ($\La=1$) the probability forms a compact spot centered close to the stable node $\phi_1^*$, with a peak height within $3\%$ of the Gaussian estimate~\eqref{eq:delta2}.

\subsection{Rounding of the bifurcation: a universal scaling law}\label{sec:rounding}

For $\La \Pe\gg1$ the orientation relaxes onto the equator, after which $\sin\theta\simeq1$ in Eq.~\eqref{eq:ang_phi} and the azimuth obeys a closed one-dimensional Langevin equation~\cite{mishra2026orientation},
\begin{align}
\mathrm{d}\phi&=-U'(\phi)\,\mathrm{d}\tau+\sqrt{\frac{2}{\Pe}}\,\mathrm{d}W_\phi,\nonumber\\
U(\phi)&=\frac{\phi}{2}-\frac{Q}{4}\sin(2\phi+\chi),
\label{eq:washboard}
\end{align}
with $Q=\sqrt{B^{2}+\La^{2}}$ and $\tan\chi=\La/B$. This is overdamped motion in a tilted periodic potential; the tilt is the angular velocity of the fluid, and the potential has wells only for $Q>1$, i.e., $\La>\La_c$. Near the saddle-node point, with $\phi=-\chi/2+x$ and $|Q-1|\ll1$, it reduces to the normal form of a noisy saddle-node bifurcation,
\begin{equation}
\mathrm{d}x=-(\nu+x^{2})\,\mathrm{d}\tau+\sqrt{\frac{2}{\Pe}}\,\mathrm{d}W,\qquad
\nu=\frac{\La_c^2-\La^2}{4}.
\label{eq:normal_form}
\end{equation}
The scaling $x=\Pe^{-1/3}y$, $\tau=\Pe^{1/3}s$ and $\nu=\Pe^{-2/3}m$ removes the noise strength and leaves a single parameter, the scaled distance $m$ from the threshold. The mean time for $y$ to pass from $+\infty$ to $-\infty$, i.e., for the particle to rotate by $\pi$, is the mean first-passage time over the cubic potential $my+y^3/3$~\cite{sigeti1989pseudo,lindner2004effects,hathcock2021reaction},
\begin{align}
\mathcal{T}(m)&=\sqrt{\pi}\int_0^{\infty}u^{-1/2}\exp\Bigl(-mu-\frac{u^{3}}{12}\Bigr)\mathrm{d}u\nonumber\\
&=\pi^2\bigl[\mathrm{Ai}^2(-m)+\mathrm{Bi}^2(-m)\bigr],
\label{eq:Tm}
\end{align}
where $\mathrm{Ai}$ and $\mathrm{Bi}$ are the Airy functions; this is the universal scaling function obtained by \citet{hathcock2021reaction} for the escape time near a noisy saddle-node bifurcation. Since the rest of the cycle takes an $O(1)$ time, the tumbling frequency near threshold has, for $\Pe^{-1/3}\ll1$, the scaling form
\begin{align}
f&=\Pe^{-1/3}\,G(m),\qquad G(m)=\frac{1}{2\mathcal{T}(m)},\nonumber\\
m&=\frac{\Pe^{2/3}}{4}\bigl(\La_c^{2}-\La^{2}\bigr).
\label{eq:scaling}
\end{align}
For $m\to+\infty$, $G\simeq\sqrt{m}/2\pi$, which is the deterministic square-root law~\eqref{eq:Omega_exact}. For $m\to-\infty$, $G\simeq(\sqrt{|m|}/2\pi)\exp(-\tfrac43|m|^{3/2})$, which is half of Kramers' rate over the barrier of the cubic potential~\cite{kramers1940brownian,risken1996fokker}, because a full rotation takes two escapes. At the deterministic threshold, $m=0$, the particle still tumbles, at the rate
\begin{equation}
f(\La_c)\simeq0.1005\,\Pe^{-1/3},
\label{eq:f_threshold}
\end{equation}
which decays only as the cube root of $\Pe$. The transition is smeared over $|m|=O(1)$, i.e., over the range
\begin{equation}
\delta\La_{\rm sm}=\frac{2}{\La_c}\,\Pe^{-2/3}
\label{eq:smear_width}
\end{equation}
of the control parameter. The same reduction applies to the noisy phase locking of Josephson junctions and other Adler-type oscillators~\cite{stratonovich1967topics,ambegaokar1969voltage}, and the exponent $1/3$ is the known thermal-rounding exponent of an overdamped particle driven through a smooth periodic potential~\cite{purrello2017creep}. For a settling oblate spheroid, \citet{mishra2026orientation} gave the exact rate of $\pi$-rotations under Eq.~\eqref{eq:washboard}, equal to $2f$, as an integral, and noted that Kramers' formula fails near the threshold. Equation~\eqref{eq:scaling} is the limit of this integral for large $\Pe$ near the threshold. By the equivalence of Sec.~\ref{sec:formulation} it holds for the settling spheroid as well.

\begin{figure*}
    \centering
    \includegraphics[width=0.92\linewidth]{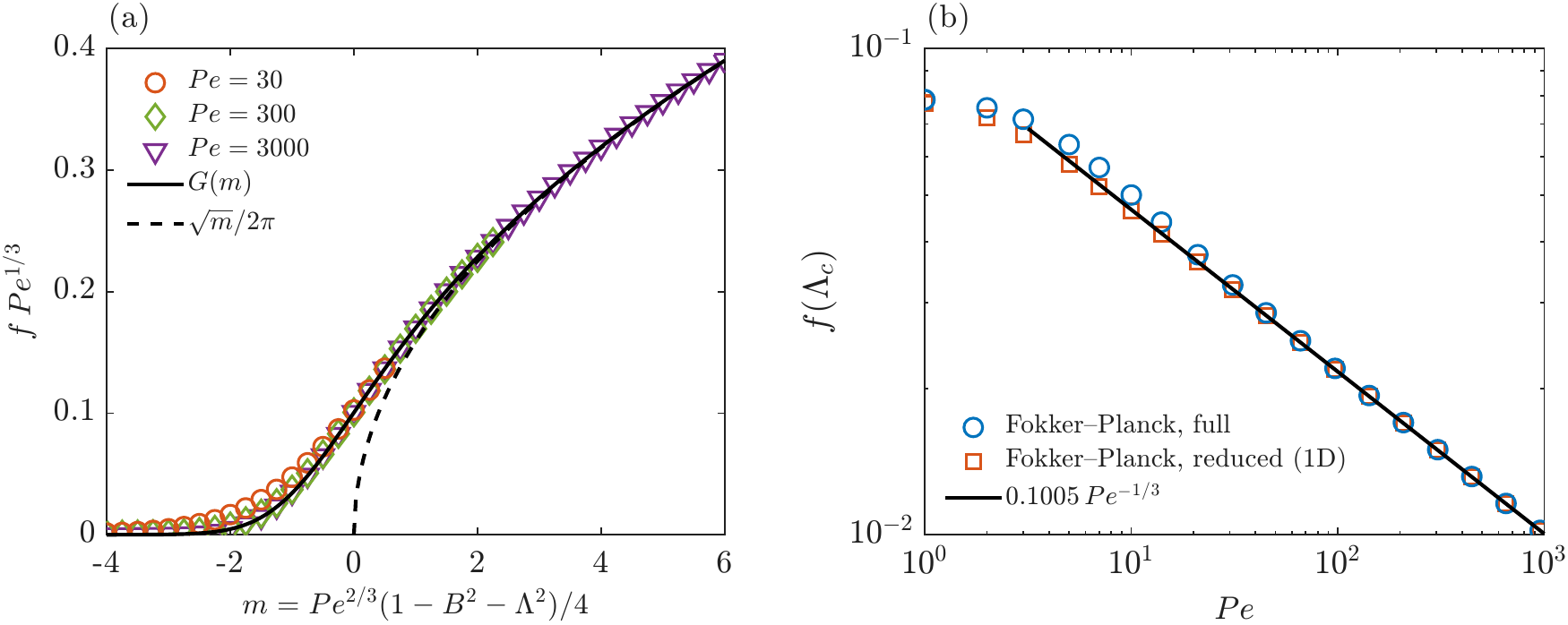}
    \caption{Test of the scaling law for $\kappa=4$. (a) Scaled tumbling frequency $f\,\Pe^{1/3}$ versus the scaled distance $m$ from threshold; without noise the particle tumbles for $m>0$. Open symbols: full Fokker--Planck equation on the sphere for $\Pe=30$, $300$ and $3000$; solid line: universal function $G(m)$, Eq.~\eqref{eq:scaling}; dashed line: deterministic square-root law $\sqrt{m}/2\pi$. (b) Tumbling frequency at the deterministic threshold, $\La=\La_c$, versus $\Pe$. Circles: full Fokker--Planck equation; squares: reduced equation~\eqref{eq:washboard}; solid line: Eq.~\eqref{eq:f_threshold}.}
    \label{fig:snic_scaling}
\end{figure*}

Figure~\ref{fig:snic_scaling}(a) tests the scaling law against the full Fokker--Planck equation on the sphere. As $\Pe$ increases, the scaled data approach the single curve $G(m)$, which contains no adjustable parameter. On the locked side the full solution exceeds the prediction, mainly because the cubic normal form underestimates the escape rate at finite $\Pe$; the excess is large at $\Pe=30$ but falls below $10\%$ at $\Pe=3000$ for $m=-2$, and the frequency itself is small there. Figure~\ref{fig:snic_scaling}(b) shows that Eq.~\eqref{eq:f_threshold} is accurate to better than $1\%$ for $\Pe\gtrsim55$, where the full and reduced equations also agree. The width in Eq.~\eqref{eq:smear_width} is consistent with Fig.~\ref{fig:main}: at $\Pe=10$ it exceeds the threshold itself, beyond the range of the scaling law, whereas at $\Pe=10^{3}$ the rounding is confined to about a tenth of the threshold. For the reference particle ($\kappa=2$), Eq.~\eqref{eq:f_threshold} also holds to within $1\%$ at the three values of $\Pe$, and the rounding narrows from about a quarter of $\La_c$ to a twentieth.

\section{Conclusion}\label{sec:concl}

We have analyzed the orientation dynamics of a small dielectric prolate spheroid in simple shear flow, illuminated by a linearly polarized beam that propagates along the vorticity axis. Any optical torque destroys the degeneracy of the Jeffery orbits, as is known for paramagnetic spheroids~\cite{sobecki2019three}. In the dipole limit a generalized orbit constant grows exactly as $e^{\La\tau/2}$, so every orientation off the vorticity axis is drawn onto the flow--gradient plane, on which the azimuth obeys the Adler equation. Tumbling ends at a saddle-node-on-invariant-circle bifurcation at $\La_c=\sqrt{1-B^2}=2\kappa/(\kappa^2+1)$. We showed from the symmetry of the full $T$-matrix torque that on the flow--gradient plane the known sinusoidal torque~\cite{simpson2007polarization,simpson2007optical,bishop2003optical} is the whole torque and is exactly proportional to $\sin2\phi$. The plane is therefore an exact invariant set, and the threshold on it is exact at every size parameter, also for an axisymmetric beam focused by axisymmetric lenses if the particle is on its axis. The plane is attracting over the range studied ($\kappa=1.5$--$5$, $ka\le1.5$, $\eps_r=2.10$), but not at every larger size. On it, finite size enters only through the equatorial coefficient $C_{\rm eq}$, which for $\eps_r>1$ increases at small $ka$ as $C_0[1+g(ka)^2]$ with $g>0$ and reaches $1.217\,C_0$ at $ka=1$ for $\kappa=2$ and $\eps_r=2.10$. Off the plane, finite size and the intensity gradient of a focused beam slow the approach by about $10\%$ for the reference particle, without changing the attractors or the threshold.

Rotational Brownian motion rounds the transition. For $\La \Pe\gg1$ the orientation distribution is confined to a band of width $O[(\La \Pe)^{-1/2}]$ about the flow--gradient plane, along which it changes, across the transition, from a continuous density that carries the tumbling current to two compact peaks. Near threshold the tumbling frequency obeys the parameter-free scaling law $f=\Pe^{-1/3}G[\Pe^{2/3}(\La_c^2-\La^2)/4]$, which the full Fokker--Planck solution approaches with increasing $\Pe$. The particle still tumbles at $\La_c$, with $f\simeq0.1005\,\Pe^{-1/3}$, and the transition is smeared over $\delta\La_{\rm sm}\simeq(2/\La_c)\Pe^{-2/3}$.

For a high-index spheroid ($\eps_r\simeq2.1$, $\kappa=2$, $a\simeq130\,\mathrm{nm}$) in water illuminated at $1064\,\mathrm{nm}$, we estimate a threshold of $\approx45$--$450\,\mathrm{mW}$ for shear rates of $10^4$--$10^5\,\mathrm{s^{-1}}$, where $\Pe\approx50$--$500$. Holding the particle against the shear is the main experimental difficulty. For a waist of $0.6\,\mu\mathrm{m}$ it calls for counterpropagating beams, a shear rate close to $10^5\,\mathrm{s^{-1}}$ and a trap centered, at threshold, within about $15\,\mathrm{nm}$ of the zero-velocity plane; tighter focusing relaxes the last two requirements but increases the gradient torque. Because the laser power changes $\La$ at fixed shear rate and, apart from the heating, at fixed $\Pe$, the transition can be crossed by varying the power alone, as long as the trap still holds the particle. At finite $\Pe$ tumbling does not cease at the threshold, which can be identified with the scaling law instead. Natural extensions include a model of a specific focusing objective and trap, oblique propagation and other polarization states, and finite Reynolds-number corrections.

\begin{acknowledgments}
We acknowledge productive discussions with members of the Roy group at IIT Madras. H.M. acknowledges the support from the Prime Minister's Research Fellow (PMRF) scheme at the Ministry of Education, Government of India (project no. SB22230347AMPMRF008746). A.R. acknowledges funding from the Anusandhan National Research Foundation and the Indian Institute of Technology Madras. A.C. acknowledges the support from the Indian Institute of Technology Madras through an Institute Postdoctoral Fellowship.
\end{acknowledgments}

\section*{Data Availability}
The data and codes that support the findings of this article are not publicly available. They will be made available upon reasonable request. 

\section*{Conflicts of Interest}
The authors have no conflicts to disclose.

\section*{AI USE DISCLOSURE}
The authors used Claude (Anthropic; Opus 5.5) to assist with drafting and language editing of the manuscript. The authors take full responsibility for the content of the article.

\appendix

\section{Brownian simulation of the particle in the trap}
\label{app:trap}

\begin{figure*}
    \centering
    \includegraphics[width=0.94\linewidth]{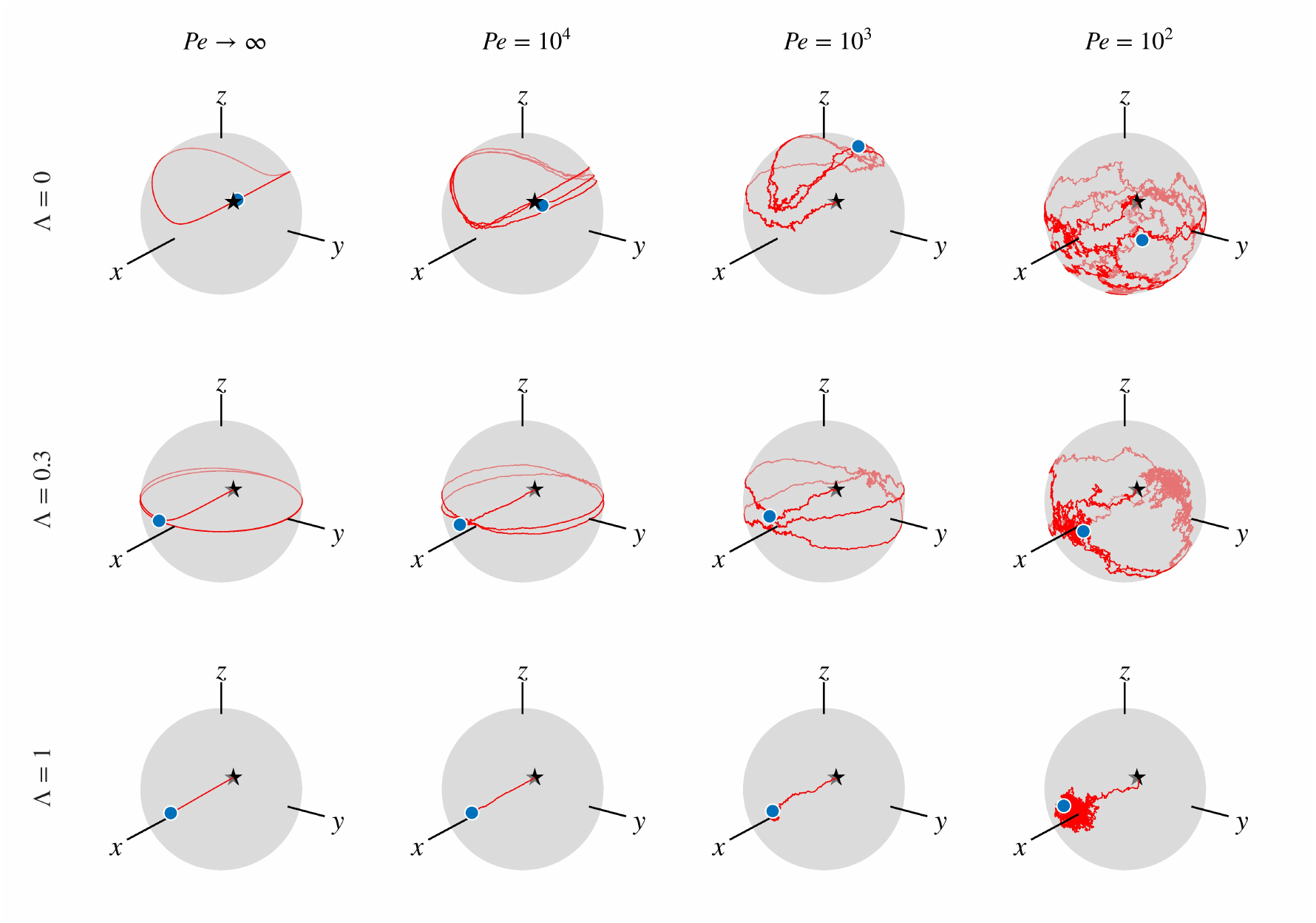}
    \caption{Single-realization orientation trajectories $\bp(\tau)$ on the unit sphere for $0\le\tau\le80$, from the Langevin equation~\eqref{eq:langevin} with $\kappa=4$ ($\La_c=0.471$) and $\Delta\tau=10^{-3}$. Columns: $\Pe\to\infty$, $10^{4}$, $10^{3}$ and $10^{2}$; rows: $\La=0$, $0.3$ and $1$. All trajectories start from $(\theta_0,\phi_0)=(\pi/3,\pi/4)$, indicated by a solid star, and the final orientations are indicated by solid circles.}
    \label{fig:Traj_Group}
\end{figure*}

The escape times in Table~\ref{tab:escape}, on which the estimates of Sec.~\ref{sec:parameters} are based, were obtained for a point particle that moves in the $(x,y)$ plane under the shear flow, the lateral gradient force of the Gaussian potential $-U_0\exp(-2r^2/w_0^2)$ and thermal noise. The Brownian motion of a harmonically trapped particle in shear flow has been analyzed~\cite{holzer2010dynamics} and measured with optical tweezers~\cite{ziehl2009direct}; here the trap has a finite depth, and the particle can escape from it. The coordinates are measured from the trap center, which is displaced by $y_0$ from the zero-velocity plane. With all lengths, including $y_0$, scaled by $w_0$ and time by $\gd^{-1}$, the equations of motion are
\begin{align}
\mathrm{d}x&=\Bigl(y+y_0-\frac{x}{\Wi}\,e^{-2r^2}\Bigr)\mathrm{d}\tau+\sqrt{2\mathcal{D}_t}\,\mathrm{d}W_x,\nonumber\\
\mathrm{d}y&=-\frac{y}{\Wi}\,e^{-2r^2}\,\mathrm{d}\tau+\sqrt{2\mathcal{D}_t}\,\mathrm{d}W_y,
\label{eq:trap_langevin}
\end{align}
with $r^2=x^2+y^2$, $\mathcal{D}_t=k_BT/(4U_0\Wi)$ and independent Wiener processes $W_x$ and $W_y$. The friction is that of the volume-equivalent sphere, and the motion along the beam axis is neglected. The equations were integrated by the Euler--Maruyama method with $\Delta\tau=0.01$, starting from the trap center, and the particle was taken as lost at $r=2$. A smaller time step ($0.0025$) and a second program based on the stochastic Heun method gave consistent results.

Table~\ref{tab:escape} lists the mean escape times at threshold for $\gd=10^5\,\mathrm{s^{-1}}$. For $y_0>0$ every run ended in an escape. The standard deviation of the escape times is at most about their mean, so the statistical error of each mean is at most about its value divided by the square root of the number of runs. For the powers below threshold quoted in Sec.~\ref{sec:parameters}, $U_0=723\,k_BT\,(\La/\La_c)$ and $\Wi$ is $\La_c/\La$ times its threshold value; each mean is from $300$ runs of at most $2\times10^4$ shear times. For the tighter beam at $0.6\La_c$ no run escaped from the centered trap by then, and $68\%$ of the runs at $y_0=15\,\mathrm{nm}$ had not ended, so the time quoted is a lower bound; the total time divided by the number of escapes gives about $5\times10^4$ shear times at this offset.

\begin{table}[t]
\caption{Mean escape time from a trap whose center is displaced by $y_0$ from the zero-velocity plane, at $\gd=10^5\,\mathrm{s^{-1}}$ and $U_0=723\,k_BT$, from Eq.~\eqref{eq:trap_langevin}. The sign $>$ marks a series in which no run escaped within the time given. The upper rows are for $w_0=0.6\,\mu\mathrm{m}$ ($\Wi=4.67$, $0.3\,w_0/\Wi=39\,\mathrm{nm}$), the last two for $w_0=0.4\,\mu\mathrm{m}$ ($\Wi=2.08$, $0.3\,w_0/\Wi=58\,\mathrm{nm}$).}
\label{tab:escape}
\begin{ruledtabular}
\begin{tabular}{cccc}
$y_0$ (nm) & Runs & Shear times & Time \\
\hline
$0$ & $40$ & $>2\times10^5$ & $>2\,\mathrm{s}$ \\
$10$ & $80$ & $1.4\times10^{6}$ & $14\,\mathrm{s}$ \\
$15$ & $150$ & $1.0\times10^{5}$ & $1.0\,\mathrm{s}$ \\
$20$ & $800$ & $1.0\times10^{4}$ & $0.1\,\mathrm{s}$ \\
$30$ & $4000$ & $420$ & $4\,\mathrm{ms}$ \\
$35$ & $4000$ & $175$ & $2\,\mathrm{ms}$ \\
\hline
$40$ & $40$ & $1.0\times10^{6}$ & $10\,\mathrm{s}$ \\
$50$ & $2000$ & $875$ & $9\,\mathrm{ms}$
\end{tabular}
\end{ruledtabular}
\end{table}

\section{Single stochastic trajectories on the unit sphere}
\label{app:trajectories}

Figure~\ref{fig:Traj_Group} shows single realizations of Eq.~\eqref{eq:langevin}. The first column reproduces the deterministic sequence of Sec.~\ref{sec:dyn}. At $\La=0$ noise makes the trajectory drift across neighboring Jeffery orbits~\cite{leal1971effect}, slowly at $\Pe=10^{4}$ and over a substantial part of the orbit family at $\Pe=10^{3}$; at $\Pe=10^{2}$ no individual orbit can be identified. For $\La=0.3$ the trajectory remains within a band about the equator whose width grows as $\Pe$ decreases, and tumbling persists. For $\La=1$ the particle, after a short approach, remains in a small cloud around the locked orientation. The optical torque thus replaces the neutral Jeffery family by an attractor, about which the noise produces only small fluctuations during the time shown.

\bibliography{references_rev}

@article{ponelies1994laser,
  author  = {Ponelies, N. and Scheef, J. and Harim, A. and Leitz, G. and Greulich, K. O.},
  title   = {Laser micromanipulators for biotechnology and genome research},
  journal = {J. Biotechnol.},
  volume  = {35},
  pages   = {109--120},
  year    = {1994},
  doi     = {10.1016/0168-1656(94)90030-2}
}

@article{bayoudh2003orientation,
  author  = {Bayoudh, S. and Nieminen, T. A. and Heckenberg, N. R. and Rubinsztein-Dunlop, H.},
  title   = {Orientation of biological cells using plane-polarized {G}aussian beam optical tweezers},
  journal = {J. Mod. Opt.},
  volume  = {50},
  pages   = {1581--1590},
  year    = {2003},
  doi     = {10.1080/0950034031000069497}
}

@article{volpe2006dynamicsAPL,
  author  = {Volpe, Giovanni and Singh, Gajendra Pratap and Petrov, Dmitri},
  title   = {Dynamics of a growing cell in an optical trap},
  journal = {Appl. Phys. Lett.},
  volume  = {88},
  pages   = {231106},
  year    = {2006},
  doi     = {10.1063/1.2213015}
}

@article{ashkin1970acceleration,
  author  = {Ashkin, A.},
  title   = {Acceleration and trapping of particles by radiation pressure},
  journal = {Phys. Rev. Lett.},
  volume  = {24},
  pages   = {156--159},
  year    = {1970},
  doi     = {10.1103/PhysRevLett.24.156}
}

@article{ashkin1986observation,
  author  = {Ashkin, A. and Dziedzic, J. M. and Bjorkholm, J. E. and Chu, Steven},
  title   = {Observation of a single-beam gradient force optical trap for dielectric particles},
  journal = {Opt. Lett.},
  volume  = {11},
  pages   = {288--290},
  year    = {1986},
  doi     = {10.1364/OL.11.000288}
}

@article{rohrbach2001optical,
  author  = {Rohrbach, Alexander and Stelzer, Ernst H. K.},
  title   = {Optical trapping of dielectric particles in arbitrary fields},
  journal = {J. Opt. Soc. Am. A},
  volume  = {18},
  pages   = {839--853},
  year    = {2001},
  doi     = {10.1364/JOSAA.18.000839}
}

@article{simpson2006numerical,
  author  = {Simpson, Stephen H. and Hanna, Simon},
  title   = {Numerical calculation of interparticle forces arising in association with holographic assembly},
  journal = {J. Opt. Soc. Am. A},
  volume  = {23},
  pages   = {1419--1431},
  year    = {2006},
  doi     = {10.1364/JOSAA.23.001419}
}

@article{nieminen2007optical,
  author  = {Nieminen, Timo A. and Loke, Vincent L. Y. and Stilgoe, Alexander B. and Kn{\"o}ner, Gregor and Bra{\'n}czyk, Agata M. and Heckenberg, Norman R. and Rubinsztein-Dunlop, Halina},
  title   = {Optical tweezers computational toolbox},
  journal = {J. Opt. A: Pure Appl. Opt.},
  volume  = {9},
  pages   = {S196--S203},
  year    = {2007},
  doi     = {10.1088/1464-4258/9/8/S12}
}

@article{sosa2009optical,
  author  = {Sosa-Mart{\'\i}nez, H{\'e}ctor and Guti{\'e}rrez-Vega, Julio C.},
  title   = {Optical forces on a {M}ie spheroidal particle arbitrarily oriented in a counterpropagating trap},
  journal = {J. Opt. Soc. Am. B},
  volume  = {26},
  pages   = {2109--2116},
  year    = {2009},
  doi     = {10.1364/JOSAB.26.002109}
}

@article{simpson2007optical,
  author  = {Simpson, Stephen H. and Hanna, Simon},
  title   = {Optical trapping of spheroidal particles in {G}aussian beams},
  journal = {J. Opt. Soc. Am. A},
  volume  = {24},
  pages   = {430--443},
  year    = {2007},
  doi     = {10.1364/JOSAA.24.000430}
}

@article{garab2005alignment,
  author  = {Garab, Gy{\H{o}}z{\H{o}} and Galajda, P{\'e}ter and Pomozi, Istv{\'a}n and Finzi, Laura and Praznovszky, T{\"u}nde and Ormos, P{\'a}l and van Amerongen, Herbert},
  title   = {Alignment of biological microparticles by a polarized laser beam},
  journal = {Eur. Biophys. J.},
  volume  = {34},
  pages   = {335--343},
  year    = {2005},
  doi     = {10.1007/s00249-004-0454-8}
}

@article{cao2014equilibrium,
  author  = {Cao, Yongyin and Song, Wenhe and Ding, Weiqiang and Sun, Fangkui and Zhu, Tongtong},
  title   = {Equilibrium orientations of oblate spheroidal particles in single tightly focused {G}aussian beams},
  journal = {Opt. Express},
  volume  = {22},
  pages   = {18113--18118},
  year    = {2014},
  doi     = {10.1364/OE.22.018113}
}

@article{li2016optical,
  author  = {Li, Manman and Yan, Shaohui and Yao, Baoli and Liang, Yansheng and Han, Guoxia and Zhang, Peng},
  title   = {Optical trapping force and torque on spheroidal {R}ayleigh particles with arbitrary spatial orientations},
  journal = {J. Opt. Soc. Am. A},
  volume  = {33},
  pages   = {1341--1347},
  year    = {2016},
  doi     = {10.1364/JOSAA.33.001341}
}

@article{li2015trapping,
  author  = {Li, Manman and Yan, Shaohui and Yao, Baoli and Lei, Ming and Yang, Yanlong and Min, Junwei and Dan, Dan},
  title   = {Trapping of {R}ayleigh spheroidal particles by highly focused radially polarized beams},
  journal = {J. Opt. Soc. Am. B},
  volume  = {32},
  pages   = {468--472},
  year    = {2015},
  doi     = {10.1364/JOSAB.32.000468}
}

@article{friese1998optical,
  author  = {Friese, M. E. J. and Nieminen, T. A. and Heckenberg, N. R. and Rubinsztein-Dunlop, H.},
  title   = {Optical alignment and spinning of laser-trapped microscopic particles},
  journal = {Nature},
  volume  = {394},
  pages   = {348--350},
  year    = {1998},
  doi     = {10.1038/28566}
}

@article{bishop2003optical,
  author  = {Bishop, Alexis I. and Nieminen, Timo A. and Heckenberg, Norman R. and Rubinsztein-Dunlop, Halina},
  title   = {Optical application and measurement of torque on microparticles of isotropic nonabsorbing material},
  journal = {Phys. Rev. A},
  volume  = {68},
  pages   = {033802},
  year    = {2003},
  doi     = {10.1103/PhysRevA.68.033802}
}

@book{bohren2008absorption,
  author    = {Bohren, Craig F. and Huffman, Donald R.},
  title     = {Absorption and Scattering of Light by Small Particles},
  publisher = {Wiley-VCH},
  address   = {Weinheim},
  year      = {1998},
  doi       = {10.1002/9783527618156}
}

@article{shelton2005nonlinearPRE,
  author  = {Shelton, W. Andrew and Bonin, Keith D. and Walker, Thad G.},
  title   = {Nonlinear motion of optically torqued nanorods},
  journal = {Phys. Rev. E},
  volume  = {71},
  pages   = {036204},
  year    = {2005},
  doi     = {10.1103/PhysRevE.71.036204}
}

@article{shao2015gold,
  author  = {Shao, Lei and Yang, Zhong-Jian and Andr{\'e}n, Daniel and Johansson, Peter and K{\"a}ll, Mikael},
  title   = {Gold nanorod rotary motors driven by resonant light scattering},
  journal = {ACS Nano},
  volume  = {9},
  pages   = {12542--12551},
  year    = {2015},
  doi     = {10.1021/acsnano.5b06311}
}

@article{he2025review,
  author  = {He, Tao and Zhang, Jingyao and Tsai, Din Ping and Zhou, Junxiao and Huang, Haiyang and Yi, Weicheng and Wei, Zeyong and Zu, Yan and Song, Qinghua and Wang, Zhanshan and Qiu, Cheng-Wei and Shi, Yuzhi and Cheng, Xinbin},
  title   = {A review on optical torques: from engineered light fields to objects},
  journal = {Opto-Electron. Sci.},
  volume  = {4},
  pages   = {250014},
  year    = {2025},
  doi     = {10.29026/oes.2025.250014}
}

@article{khan2024electromagnetic,
  author  = {Khan, Mohd. Meraj and Thampi, Sumesh P. and Roy, Anubhab},
  title   = {Electromagnetic scattering by curved surfaces and calculation of radiation force: {L}attice {B}oltzmann simulations},
  journal = {J. Appl. Phys.},
  volume  = {136},
  pages   = {193104},
  year    = {2024},
  doi     = {10.1063/5.0234413}
}

@article{khan2026lattice,
  author  = {Khan, Mohd. Meraj and Thampi, Sumesh P. and Roy, Anubhab},
  title   = {Lattice {B}oltzmann method for electromagnetic wave scattering},
  journal = {J. Quant. Spectrosc. Radiat. Transfer},
  volume  = {359},
  pages   = {109944},
  year    = {2026},
  doi     = {10.1016/j.jqsrt.2026.109944}
}

@article{pedaci2011excitable,
  author  = {Pedaci, Francesco and Huang, Zhuangxiong and van Oene, Maarten and Barland, Stephane and Dekker, Nynke H.},
  title   = {Excitable particles in an optical torque wrench},
  journal = {Nat. Phys.},
  volume  = {7},
  pages   = {259--264},
  year    = {2011},
  doi     = {10.1038/nphys1862}
}

@article{jeffery1922motion,
  author  = {Jeffery, G. B.},
  title   = {The motion of ellipsoidal particles immersed in a viscous fluid},
  journal = {Proc. R. Soc. London, Ser. A},
  volume  = {102},
  pages   = {161--179},
  year    = {1922},
  doi     = {10.1098/rspa.1922.0078}
}

@article{hinch1972effect,
  author  = {Hinch, E. J. and Leal, L. G.},
  title   = {The effect of {B}rownian motion on the rheological properties of a suspension of non-spherical particles},
  journal = {J. Fluid Mech.},
  volume  = {52},
  pages   = {683--712},
  year    = {1972},
  doi     = {10.1017/S002211207200271X}
}

@article{subramanian2005inertial,
  author  = {Subramanian, G. and Koch, Donald L.},
  title   = {Inertial effects on fibre motion in simple shear flow},
  journal = {J. Fluid Mech.},
  volume  = {535},
  pages   = {383--414},
  year    = {2005},
  doi     = {10.1017/S0022112005004829}
}

@article{dabade2016effect,
  author  = {Dabade, Vivekanand and Marath, Navaneeth K. and Subramanian, Ganesh},
  title   = {The effect of inertia on the orientation dynamics of anisotropic particles in simple shear flow},
  journal = {J. Fluid Mech.},
  volume  = {791},
  pages   = {631--703},
  year    = {2016},
  doi     = {10.1017/jfm.2016.14}
}

@article{mishra2026orientation,
  author  = {Mishra, Himanshu and Roy, Anubhab},
  title   = {Orientation dynamics of a settling spheroid in simple shear flow: bifurcations and stochastic alignment},
  journal = {J. Fluid Mech.},
  volume  = {1050},
  pages   = {A22},
  year    = {2027},
  doi     = {10.1017/jfm.2026.12385}
}

@article{allan1962particle,
  author  = {Allan, R. S. and Mason, S. G.},
  title   = {Particle behaviour in shear and electric fields. {II}. {R}igid rods and spherical doublets},
  journal = {Proc. R. Soc. London, Ser. A},
  volume  = {267},
  pages   = {62--76},
  year    = {1962},
  doi     = {10.1098/rspa.1962.0083}
}

@article{chaffey1964particle,
  author  = {Chaffey, C. E. and Mason, S. G.},
  title   = {Particle behavior in shear and electric fields. {III}. {R}igid spheroids and discs},
  journal = {J. Colloid Sci.},
  volume  = {19},
  pages   = {525--548},
  year    = {1964},
  doi     = {10.1016/0095-8522(64)90068-6}
}

@article{sobecki2018dynamics,
  author  = {Sobecki, Christopher A. and Zhang, Jie and Zhang, Yanzhi and Wang, Cheng},
  title   = {Dynamics of paramagnetic and ferromagnetic ellipsoidal particles in shear flow under a uniform magnetic field},
  journal = {Phys. Rev. Fluids},
  volume  = {3},
  pages   = {084201},
  year    = {2018},
  doi     = {10.1103/PhysRevFluids.3.084201}
}

@article{sobecki2019three,
  author  = {Sobecki, Christopher A. and Zhang, Yanzhi and Wang, Cheng},
  title   = {Three-dimensional rotation of paramagnetic and ferromagnetic prolate spheroids in simple shear and uniform magnetic field},
  journal = {Phys. Fluids},
  volume  = {31},
  pages   = {102005},
  year    = {2019},
  doi     = {10.1063/1.5123596}
}

@article{kumaran2020bifurcations,
  author  = {Kumaran, V.},
  title   = {Bifurcations in the dynamics of a dipolar spheroid in a shear flow subjected to an external field},
  journal = {Phys. Rev. Fluids},
  volume  = {5},
  pages   = {033701},
  year    = {2020},
  doi     = {10.1103/PhysRevFluids.5.033701}
}

@article{kumaran2021dynamics,
  author  = {Kumaran, V.},
  title   = {Dynamics of polarizable spheroid in a shear flow subjected to a parallel magnetic field},
  journal = {Phys. Rev. Fluids},
  volume  = {6},
  pages   = {043702},
  year    = {2021},
  doi     = {10.1103/PhysRevFluids.6.043702}
}

@article{kumaran2021steady,
  author  = {Kumaran, V.},
  title   = {Steady and rotating states of a polarizable spheroid subjected to a magnetic field and a shear flow},
  journal = {Phys. Rev. Fluids},
  volume  = {6},
  pages   = {063701},
  year    = {2021},
  doi     = {10.1103/PhysRevFluids.6.063701}
}

@article{strand1992dynamics,
  author  = {Strand, S. R. and Kim, S.},
  title   = {Dynamics and rheology of a dilute suspension of dipolar nonspherical particles in an external field: {P}art 1. {S}teady shear flows},
  journal = {Rheol. Acta},
  volume  = {31},
  pages   = {94--117},
  year    = {1992},
  doi     = {10.1007/bf00396471}
}

@article{almog1998rheology,
  author  = {Almog, Y. and Frankel, I.},
  title   = {Rheology of dilute suspensions of {B}rownian dipolar axisymmetric particles},
  journal = {J. Fluid Mech.},
  volume  = {366},
  pages   = {289--310},
  year    = {1998},
  doi     = {10.1017/s0022112098001360}
}

@article{brenner1974transport,
  author  = {Brenner, H. and Condiff, D. W.},
  title   = {Transport mechanics in systems of orientable particles. {IV}. {C}onvective transport},
  journal = {J. Colloid Interface Sci.},
  volume  = {47},
  pages   = {199--264},
  year    = {1974},
  doi     = {10.1016/0021-9797(74)90093-9}
}

@article{sigeti1989pseudo,
  author  = {Sigeti, D. and Horsthemke, W.},
  title   = {Pseudo-regular oscillations induced by external noise},
  journal = {J. Stat. Phys.},
  volume  = {54},
  pages   = {1217--1222},
  year    = {1989},
  doi     = {10.1007/BF01044713}
}

@article{lindner2004effects,
  author  = {Lindner, B. and Garc{\'\i}a-Ojalvo, J. and Neiman, A. and Schimansky-Geier, L.},
  title   = {Effects of noise in excitable systems},
  journal = {Phys. Rep.},
  volume  = {392},
  pages   = {321--424},
  year    = {2004},
  doi     = {10.1016/j.physrep.2003.10.015}
}

@article{purrello2017creep,
  author  = {Purrello, V. H. and Iguain, J. L. and Kolton, A. B. and Jagla, E. A.},
  title   = {Creep and thermal rounding close to the elastic depinning threshold},
  journal = {Phys. Rev. E},
  volume  = {96},
  pages   = {022112},
  year    = {2017},
  doi     = {10.1103/PhysRevE.96.022112}
}

@article{hathcock2021reaction,
  author  = {Hathcock, David and Sethna, James P.},
  title   = {Reaction rates and the noisy saddle-node bifurcation: {R}enormalization group for barrier crossing},
  journal = {Phys. Rev. Res.},
  volume  = {3},
  pages   = {013156},
  year    = {2021},
  doi     = {10.1103/PhysRevResearch.3.013156}
}

@book{kim2013microhydrodynamics,
  author    = {Kim, Sangtae and Karrila, Seppo J.},
  title     = {Microhydrodynamics: Principles and Selected Applications},
  publisher = {Butterworth-Heinemann},
  address   = {Boston},
  year      = {1991}
}

@article{bretherton1962motion,
  author  = {Bretherton, F. P.},
  title   = {The motion of rigid particles in a shear flow at low {R}eynolds number},
  journal = {J. Fluid Mech.},
  volume  = {14},
  pages   = {284--304},
  year    = {1962},
  doi     = {10.1017/S002211206200124X}
}

@article{bishop2004optical,
  author  = {Bishop, Alexis I. and Nieminen, Timo A. and Heckenberg, Norman R. and Rubinsztein-Dunlop, Halina},
  title   = {Optical microrheology using rotating laser-trapped particles},
  journal = {Phys. Rev. Lett.},
  volume  = {92},
  pages   = {198104},
  year    = {2004},
  doi     = {10.1103/PhysRevLett.92.198104}
}

@article{hale1973optical,
  author  = {Hale, George M. and Querry, Marvin R.},
  title   = {Optical constants of water in the 200-nm to 200-$\mu$m wavelength region},
  journal = {Appl. Opt.},
  volume  = {12},
  pages   = {555--563},
  year    = {1973},
  doi     = {10.1364/AO.12.000555}
}

@article{luke2015broadband,
  author  = {Luke, Kevin and Okawachi, Yoshitomo and Lamont, Michael R. E. and Gaeta, Alexander L. and Lipson, Michal},
  title   = {Broadband mid-infrared frequency comb generation in a {Si$_3$N$_4$} microresonator},
  journal = {Opt. Lett.},
  volume  = {40},
  pages   = {4823--4826},
  year    = {2015},
  doi     = {10.1364/OL.40.004823}
}

@article{peterman2003laser,
  author  = {Peterman, Erwin J. G. and Gittes, Frederick and Schmidt, Christoph F.},
  title   = {Laser-induced heating in optical traps},
  journal = {Biophys. J.},
  volume  = {84},
  pages   = {1308--1316},
  year    = {2003},
  doi     = {10.1016/S0006-3495(03)74946-7}
}

@article{XuLockTropea2008,
  author  = {Xu, Feng and Lock, James A. and Gouesbet, G{\'e}rard and Tropea, Cameron},
  title   = {Radiation torque exerted on a spheroid: {A}nalytical solution},
  journal = {Phys. Rev. A},
  volume  = {78},
  pages   = {013843},
  year    = {2008},
  doi     = {10.1103/PhysRevA.78.013843}
}

@article{borghese2006radiation,
  author  = {Borghese, Ferdinando and Denti, Paolo and Saija, Rosalba and Iat{\`i}, Maria A.},
  title   = {Radiation torque on nonspherical particles in the transition matrix formalism},
  journal = {Opt. Express},
  volume  = {14},
  pages   = {9508--9521},
  year    = {2006},
  doi     = {10.1364/OE.14.009508}
}

@article{draine1996radiativeApJ,
  author  = {Draine, B. T. and Weingartner, J. C.},
  title   = {Radiative torques on interstellar grains. {I}. {S}uperthermal spin-up},
  journal = {Astrophys. J.},
  volume  = {470},
  pages   = {551--565},
  year    = {1996},
  doi     = {10.1086/177887}
}

@article{LazarianHoang2007,
  author  = {Lazarian, A. and Hoang, Thiem},
  title   = {Radiative torques: analytical model and basic properties},
  journal = {Mon. Not. R. Astron. Soc.},
  volume  = {378},
  pages   = {910--946},
  year    = {2007},
  doi     = {10.1111/j.1365-2966.2007.11817.x}
}

@article{nieminen2009symmetry,
  author  = {Nieminen, Timo A. and Asavei, Theodor and Loke, Vincent L. Y. and Heckenberg, Norman R. and Rubinsztein-Dunlop, Halina},
  title   = {Symmetry and the generation and measurement of optical torque},
  journal = {J. Quant. Spectrosc. Radiat. Transfer},
  volume  = {110},
  pages   = {1472--1482},
  year    = {2009},
  doi     = {10.1016/j.jqsrt.2009.03.013}
}

@book{Mishchenko2002,
  author    = {Mishchenko, Michael I. and Travis, Larry D. and Lacis, Andrew A.},
  title     = {Scattering, Absorption, and Emission of Light by Small Particles},
  publisher = {Cambridge University Press},
  address   = {Cambridge},
  year      = {2002}
}

@article{Waterman1971,
  author  = {Waterman, P. C.},
  title   = {Symmetry, unitarity, and geometry in electromagnetic scattering},
  journal = {Phys. Rev. D},
  volume  = {3},
  pages   = {825--839},
  year    = {1971},
  doi     = {10.1103/PhysRevD.3.825}
}

@article{SMARTIES,
  author  = {Somerville, W. R. C. and Augui{\'e}, B. and Le Ru, E. C.},
  title   = {{SMARTIES}: {U}ser-friendly codes for fast and accurate calculations of light scattering by spheroids},
  journal = {J. Quant. Spectrosc. Radiat. Transfer},
  volume  = {174},
  pages   = {39--55},
  year    = {2016},
  doi     = {10.1016/j.jqsrt.2016.01.005}
}

@article{MeierWokaun1983,
  author  = {Meier, M. and Wokaun, A.},
  title   = {Enhanced fields on large metal particles: dynamic depolarization},
  journal = {Opt. Lett.},
  volume  = {8},
  pages   = {581--583},
  year    = {1983},
  doi     = {10.1364/OL.8.000581}
}

@article{moroz2009depolarization,
  author  = {Moroz, Alexander},
  title   = {Depolarization field of spheroidal particles},
  journal = {J. Opt. Soc. Am. B},
  volume  = {26},
  pages   = {517--527},
  year    = {2009},
  doi     = {10.1364/JOSAB.26.000517}
}

@article{Draine1993,
  author  = {Draine, B. T. and Goodman, Jeremy},
  title   = {Beyond {C}lausius--{M}ossotti: wave propagation on a polarizable point lattice and the discrete dipole approximation},
  journal = {Astrophys. J.},
  volume  = {405},
  pages   = {685--697},
  year    = {1993},
  doi     = {10.1086/172396}
}

@article{Somerville2013,
  author  = {Somerville, W. R. C. and Augui{\'e}, B. and Le Ru, E. C.},
  title   = {A new numerically stable implementation of the {T}-matrix method for electromagnetic scattering by spheroidal particles},
  journal = {J. Quant. Spectrosc. Radiat. Transfer},
  volume  = {123},
  pages   = {153--168},
  year    = {2013},
  doi     = {10.1016/j.jqsrt.2013.01.023}
}

@article{adler1946study,
  author  = {Adler, R.},
  title   = {A study of locking phenomena in oscillators},
  journal = {Proc. IRE},
  volume  = {34},
  pages   = {351--357},
  year    = {1946},
  doi     = {10.1109/JRPROC.1946.229930}
}

@article{perrin1934mouvement,
  author  = {Perrin, F.},
  title   = {Mouvement brownien d'un ellipso{\"\i}de ({I}). {D}ispersion di{\'e}lectrique pour des mol{\'e}cules ellipso{\"\i}dales},
  journal = {J. Phys. Radium},
  volume  = {5},
  pages   = {497--511},
  year    = {1934},
  doi     = {10.1051/jphysrad:01934005010049700}
}

@article{talbot2024exploring,
  author  = {Talbot, J. and Antoine, C. and Claudin, P. and Somfai, E. and B{\"o}rzs{\"o}nyi, T.},
  title   = {Exploring noisy {J}effery orbits: {A} combined {F}okker--{P}lanck and {L}angevin analysis in two and three dimensions},
  journal = {Phys. Rev. E},
  volume  = {110},
  pages   = {044143},
  year    = {2024},
  doi     = {10.1103/PhysRevE.110.044143}
}

@article{leal1971effect,
  author  = {Leal, L. G. and Hinch, E. J.},
  title   = {The effect of weak {B}rownian rotations on particles in shear flow},
  journal = {J. Fluid Mech.},
  volume  = {46},
  pages   = {685--703},
  year    = {1971},
  doi     = {10.1017/S0022112071000788}
}

@book{risken1996fokker,
  author    = {Risken, H.},
  title     = {The {F}okker--{P}lanck Equation: Methods of Solution and Applications},
  edition   = {2nd},
  publisher = {Springer},
  address   = {Berlin},
  year      = {1996},
  doi       = {10.1007/978-3-642-61544-3}
}

@book{doi1986theory,
  author    = {Doi, M. and Edwards, S. F.},
  title     = {The Theory of Polymer Dynamics},
  publisher = {Oxford University Press},
  address   = {Oxford},
  year      = {1986}
}

@article{kramers1940brownian,
  author  = {Kramers, H. A.},
  title   = {Brownian motion in a field of force and the diffusion model of chemical reactions},
  journal = {Physica},
  volume  = {7},
  pages   = {284--304},
  year    = {1940},
  doi     = {10.1016/S0031-8914(40)90098-2}
}

@book{stratonovich1967topics,
  author    = {Stratonovich, R. L.},
  title     = {Topics in the Theory of Random Noise},
  volume    = {II},
  publisher = {Gordon and Breach},
  address   = {New York},
  year      = {1967}
}

@article{ambegaokar1969voltage,
  author  = {Ambegaokar, Vinay and Halperin, B. I.},
  title   = {Voltage due to thermal noise in the dc {J}osephson effect},
  journal = {Phys. Rev. Lett.},
  volume  = {22},
  pages   = {1364--1366},
  year    = {1969},
  doi     = {10.1103/PhysRevLett.22.1364}
}

@article{kienle2011shear,
  author  = {Kienle, Diego and Bammert, Jochen and Zimmermann, Walter},
  title   = {Shear-flow-enhanced barrier crossing},
  journal = {Phys. Rev. E},
  volume  = {84},
  pages   = {042102},
  year    = {2011},
  doi     = {10.1103/PhysRevE.84.042102}
}

@article{holzer2010dynamics,
  author  = {Holzer, Lukas and Bammert, Jochen and Rzehak, Roland and Zimmermann, Walter},
  title   = {Dynamics of a trapped {B}rownian particle in shear flows},
  journal = {Phys. Rev. E},
  volume  = {81},
  pages   = {041124},
  year    = {2010},
  doi     = {10.1103/PhysRevE.81.041124}
}

@article{ziehl2009direct,
  author  = {Ziehl, A. and Bammert, J. and Holzer, L. and Wagner, C. and Zimmermann, W.},
  title   = {Direct measurement of shear-induced cross-correlations of {B}rownian motion},
  journal = {Phys. Rev. Lett.},
  volume  = {103},
  pages   = {230602},
  year    = {2009},
  doi     = {10.1103/PhysRevLett.103.230602}
}

@article{simpson2007polarization,
  author  = {Simpson, Stephen H. and Benito, David C. and Hanna, Simon},
  title   = {Polarization-induced torque in optical traps},
  journal = {Phys. Rev. A},
  volume  = {76},
  pages   = {043408},
  year    = {2007},
  doi     = {10.1103/PhysRevA.76.043408}
}

@article{Draine1988,
  author  = {Draine, B. T.},
  title   = {The discrete-dipole approximation and its application to interstellar graphite grains},
  journal = {Astrophys. J.},
  volume  = {333},
  pages   = {848--872},
  year    = {1988},
  doi     = {10.1086/166795}
}

@article{baudoin2017stochastic,
  author  = {Baudoin, Fabrice and Wang, Jing},
  title   = {Stochastic areas, winding numbers and {H}opf fibrations},
  journal = {Probab. Theory Relat. Fields},
  volume  = {169},
  pages   = {977--1005},
  year    = {2017},
  doi     = {10.1007/s00440-016-0745-x}
}

@misc{baudoin2024law,
  author        = {Baudoin, Fabrice and Kuijper, Teije},
  title         = {On the law of the index of {B}rownian loops related to the {H}opf and anti-de {S}itter fibrations},
  year          = {2024},
  eprint        = {2410.06824},
  archiveprefix = {arXiv},
  primaryclass  = {math.PR}
}

@article{wu2007new,
  author  = {Wu, Yu Ling and Brand, Joost H. J. and van Gemert, Josephus L. A. and Verkerk, Jaap and Wisman, Hans and van Blaaderen, Alfons and Imhof, Arnout},
  title   = {A new parallel plate shear cell for in situ real-space measurements of complex fluids under shear flow},
  journal = {Rev. Sci. Instrum.},
  volume  = {78},
  pages   = {103902},
  year    = {2007},
  doi     = {10.1063/1.2794226}
}

\end{document}